\documentclass[10pt,twocolumn,preprintnumbers,prd,superscriptaddress,nofootinbib,floatfix,showpacs,showkeys,aps]{revtex4-1}

\usepackage{amsmath}
\usepackage{amsfonts}
\usepackage{amssymb}
\usepackage{graphicx}
\usepackage[titletoc]{appendix}
\usepackage{color}
\usepackage{hyperref}
\usepackage{cleveref}
\usepackage[rightcaption]{sidecap}
\usepackage{subcaption}
\usepackage{comment}

\usepackage{mathtools}

\usepackage{dcolumn}

\usepackage{ragged2e}
\usepackage{caption}
\DeclareCaptionJustification{justified}{\justifying}
\usepackage{array}
\usepackage{ctable}
\usepackage{multirow}
\usepackage{siunitx}
\usepackage{tabularx}
\usepackage{booktabs}
\usepackage{supertabular}
\usepackage{verbatim}

\usepackage{cancel}
\usepackage{graphicx}
\usepackage{dcolumn}
\usepackage{bm}
\usepackage{braket}

\begin{document}

\title{Inflationary particle production from Pauli-Fierz massive gravitons}

\author{Mattia Dubbini}
\email{mattia.dubbini@unicam.it}
\affiliation{University of Camerino, Via Madonna delle Carceri, Camerino, 62032, Italy.}
\affiliation{Istituto Nazionale di Fisica Nucleare (INFN), Sezione di Perugia, Perugia, 06123, Italy.}

\author{Orlando Luongo}
\email{orlando.luongo@unicam.it}
\affiliation{University of Camerino, Via Madonna delle Carceri, Camerino, 62032, Italy.}
\affiliation{Istituto Nazionale di Fisica Nucleare (INFN), Sezione di Perugia, Perugia, 06123, Italy.}
\affiliation{Department of Mathematics and Physics, SUNY Polytechnic Institute, Utica, NY 13502, USA.}
\affiliation{INAF - Osservatorio Astronomico di Brera, Milano, Italy.}
\affiliation{Al-Farabi Kazakh National University, Almaty, 050040, Kazakhstan.}

\author{Tommaso Mengoni}
\email{tommaso.mengoni@unicam.it}
\affiliation{University of Camerino, Via Madonna delle Carceri, Camerino, 62032, Italy.}
\affiliation{Istituto Nazionale di Fisica Nucleare (INFN), Sezione di Perugia, Perugia, 06123, Italy.}
\affiliation{INAF - Osservatorio Astronomico di Brera, Milano, Italy.}

\begin{abstract}
We investigate the production of scalar particles from massive gravitons in a conformally flat spacetime during inflation. To do so, we consider quantized metric perturbations within the Pauli-Fierz theory. Specifically, we replace the classical metric perturbations with massive quantum spin-2 fields, whose excitations correspond to massive gravitons. The corresponding particle abundance may provide a quadratic quantum correction to the semiclassical mechanism of gravitational particle production. As a benchmark, we study the production process in Minkowski spacetime, computing the graviton decay rate. We then generalize the analysis to a conformally flat de Sitter universe. We thus modify the Pauli-Fierz Lagrangian to ensure the correct number of propagating degrees of freedom for the massive graviton, that is, one scalar mode, two transverse vector modes and two transverse and traceless tensor modes. Scalar and vector modes need to be canonically normalized to consistently estimate their contributions to particle production. We compute the production amplitude for the process $h\to\phi\phi$ and characterize the process in terms of the initial and final particle states. As a regularization prescription, we restrict our analysis to super-Hubble modes, thereby enhancing the classical predictability of the model. Finally, we show how the scalar, vector and tensor contributions to the number density of produced particles depend on the graviton mass. Specifically, we restrict our analysis to masses well within the range allowed by the Higuchi bound. Within the investigated mass range, the comoving abundance decreases with increasing graviton mass, with the scalar sector providing the dominant contribution.
\end{abstract}

\keywords{Gravitational particle production; massive gravitons; Pauli-Fierz theory; Higuchi bound}

\pacs{04.62.+v, 14.70.Kv, 04.50.Kd, 98.80.Cq, 04.60.-m}

\maketitle
\tableofcontents

\section{Introduction}{\label{intro}}

Particle production from the vacuum is a well-established phenomenon \cite{Khosravi:2010yu, Grib:2016thj, Hashiba:2020rsi, Navarro-Salas:2022zeq}. Quantum field theory describes the vacuum state as a non-empty system, in which virtual particle-antiparticle pairs are continuously created and annihilated through instantaneous violations of the conservation of energy, according to the Heisenberg uncertainty principle. The physical consequences of vacuum fluctuations can be observed in several cases, including the Casimir effect \cite{casimir1948attraction, Lambrecht:2011np, Nguyen:2026poy, Bulgarelli:2025riv} and the Lamb shift \cite{Fosco:2026qrr, Pineda:1997ie, Correa:2023pwg, Billaud:2012ctq}. Under certain conditions, such as strong external fields \cite{Bastero-Gil:2023mxm, Bastero-Gil:2025nfi, Kamarpour:2023mhw, Shakeri:2019mnt, Dubbini:2026waa, Lozanov:2018kpk, VicenteGarcia-Consuegra:2026vaf, VicenteGarcia-Consuegra:2025lkh} or a rapid expansion of spacetime \cite{Parker:2012at, Batista:2007gd, Barrow:2008sn}, the virtual pairs can transform into real particles.

In cosmology, particle creation from the vacuum can occur as a direct consequence of the expansion of the universe \cite{PhysRevLett.21.562, Parker:1969au, Parker:1971pt}. First introduced by Parker \cite{Parker:1969au}, this effect has been extensively studied in the scientific literature. Early investigations considered a homogeneous and isotropic expanding spacetime \cite{PhysRevLett.21.562, PhysRevD.17.964}, described by the Friedmann-Robertson-Walker metric. In this scenario, the gravitational energy carried by the expansion leads to particle-antiparticle pair production from the vacuum. From a mathematical perspective, this is realized through a nontrivial mixing of positive- and negative-frequency modes \cite{Birrell:1982ix, Ford:2021syk, RevModPhys.96.045005}. The so-obtained particle abundance can then be computed with the Bogoliubov formalism.

The Parker effect has numerous applications in early universe cosmology, such as baryogenesis \cite{Bambi:2006hp, Hashiba:2019mzm, Bernal:2021kaj, PhysRevD.106.075006, PhysRevD.107.063537, Dubbini:2025hcw, Dubbini:2025jjz, Dubbini:2025xvg, Maleknejad:2020yys, Maleknejad:2020pec}, reheating \cite{PhysRevD.64.023509, Feng:2002nb, Chun:2009yu, Bettoni:2021zhq} and primordial black hole generation \cite{Erfani:2015rqv, Hooper:2019gtx} and may also play a relevant role in explaining the origin of dark matter \cite{PhysRevD.59.023501, PhysRevD.64.043503, PhysRevD.67.083514, PhysRevD.93.103520, PhysRevD.96.103540, PhysRevD.59.023501, Ema:2018ucl, Belfiglio:2024xqt, Belfiglio:2025chv}. Gravitational particle production (GPP) can be significantly enhanced \cite{Frieman:1985fr, Cespedes:1989kh, PhysRevD.45.4428, Belfiglio:2024swy, Belfiglio:2026umv} by introducing inhomogeneities into a homogeneous and isotropic background. The presence of inhomogeneities enables particle production even for conformally coupled massless particles, whose gravitational production would otherwise be suppressed. Further, the introduction of inhomogeneities into a classical homogeneous and isotropic background explicitly breaks translation invariance. Particle pairs with nonzero total momentum can thus be produced and, consequently, the overall particle production process is enhanced \cite{Frieman:1985fr, Ford:1986sy, Cespedes:1989kh, Ford:2021syk}. This mechanism is particularly relevant during inflation, when inhomogeneous quantum fluctuations of the inflaton are amplified by the accelerated cosmological expansion \cite{Ford:1986sy, PhysRevD.37.3428, PhysRevD.59.023501, PhysRevD.101.083516, PhysRevD.101.123522}. Owing to the relation between spacetime curvature and the energy components of the universe, these fluctuations induce inhomogeneous metric perturbations, enhancing particle production processes.

Motivated by the above considerations, we here keep the cosmological background classical and promote the metric perturbation \cite{Kolb:2023dzp, Verner:2025ise} to a massive\footnote{See Ref. \cite{Dubbini:2026kzg} for the massless analogue.} quantum spin-2 field\footnote{Other applications involving quantized gravitational perturbations can be found, for instance, in Refs. \cite{Luongo:2025ovo, Luongo:2026ndg, Mengoni:2026clb}.}. Pauli-Fierz theory provides the natural description for a free massive relativistic spin-2 field \cite{Fierz:1939ix, Hinterbichler:2011tt, deRham:2026pxl}. It is the unique extension of linearized gravity for massive gravitons that accounts for the correct number of propagating degrees of freedom, guaranteeing both the transversality and tracelessness conditions for the tensor field. These constraints reduce the field equations to massive Klein-Gordon equations for each field component, making the theory amenable to quantization.

Within this framework, we consider the interaction between the tensor field and a real quantum scalar field, emerging naturally from the first order perturbative expansion of the scalar field Lagrangian. We study the production of two scalar particles from a massive graviton\footnote{For more details about gravitational perturbations, see Ref. \cite{Mukhanov:1990me}.}. In this respect, our approach differs from the semiclassical description, in which a classical metric perturbation acts as an external source. Accordingly, we formulate gravitational particle production in terms of a transition amplitude between quantum particle states. This provides a second order quantum correction to the particle abundance predicted by the Parker effect within the semiclassical Bogoliubov formalism.

As a benchmark, we start our analysis by considering scalar particle production in a flat spacetime. In this simplified scenario, the process is interpreted as the decay of a massive spin-2 particle into two scalar particles. However, in an expanding universe, we can rely on the Minkowski approximation only as long as the decay rate of the considered process is much greater than the Hubble rate. The Minkowski treatment has thus a rather limited validity. Consequently, we extend the analysis to curved spacetime, focusing on an inflationary universe \cite{Buchbinder:1999ar, Deser:2006sq, deRham:2010ik, PhysRevD.90.123013, Fecit:2023kah, Farolfi:2025knq}. In particular, we model the inflationary epoch with a conformally flat de Sitter spacetime and, consequently, we generalize Pauli-Fierz theory to this geometry \cite{PhysRevD.80.104031, Deser:2001wx, deRham:2012kf}. This generalization requires the background spacetime to be an Einstein spacetime to guarantee both the correct number of propagating degrees of freedom for the massive spin-2 field and the gauge symmetry in the massless case. The de Sitter geometry thus satisfies the requirements for extending the Minkowski theory to curved spacetime.

Employing a scalar-vector-tensor (SVT) decomposition of the spin-2 field, we solve the equations of motion for the scalar, vector and tensor sectors, imposing Bunch-Davies initial conditions for the free field modes and exploiting the transversality and tracelessness conditions to determine the remaining modes. We further canonically normalize the scalar and vector modes to consistently determine the corresponding physical quantities. Moreover, to regularize the ultraviolet (UV) sensitivity associated with the Bunch-Davies vacuum, we restrict our analysis to modes deeply outside the Hubble horizon. In this way, we only account for the classical particle contribution to the production process, enhancing the predictability of our model in terms of classical physical observables.

After obtaining the mode solutions, we compute the production amplitude. We study the particle number spectrum in terms of both the initial and final particle states, characterizing the production with respect to the initial particle momentum, the momenta of the produced particles and their emission angle. Afterwards, we investigate how the  comoving abundance depends on the spin-2 field mass, distinguishing among the scalar, vector and tensor contributions. In this regard, the Higuchi bound \cite{Higuchi:1986py, Fasiello:2012rw, Luben:2020wim, deRham:2026zqu} requires the squared mass of a massive graviton in de Sitter spacetime to be at least twice the squared inflationary Hubble rate, to avoid ghost modes in the scalar sector. This leaves an interval of forbidden masses between the massless and partially massless cases, the latter occurring at saturation of the Higuchi bound \cite{Deser:2001pe, deRham:2012kf}, where the scalar mode does not propagate. We do not attempt to recover the massless and partially massless limits continuously, since the massless, partially massless and massive sectors have different gauge structures and numbers of degrees of freedom. We thus restrict our analysis to the mass range allowed by the Higuchi bound, excluding its saturation. Within this range, we distinguish between the massive and super-massive regimes, in which the squared graviton mass is below and above nine quarters of the squared inflationary Hubble rate, respectively.

The paper is organized as follows. In Sec.~\ref{Pauli-Fierz-flat}, we review the Pauli-Fierz theory in Minkowski spacetime. In Sec.~\ref{flat-production}, we quantize the tensor and scalar fields and study the decay process in flat spacetime. In Sec.~\ref{Pauli-Fierz-curved}, we generalize the Pauli-Fierz theory to a conformally flat de Sitter background and derive the corresponding SVT mode equations. We then solve these equations and discuss the canonical normalization of the scalar and vector modes. In Sec.~\ref{curved-production}, we investigate scalar particle production during inflation in the massive and super-massive regimes. To do so, we compute the amplitude, study the particle number spectrum and investigate the dependence of the particle abundance on the graviton mass. Finally, in Sec.~\ref{conclusions}, we summarize our results and discuss their implications.

\section{The Pauli-Fierz theory in flat spacetime}{\label{Pauli-Fierz-flat}}

The Pauli-Fierz Lagrangian \cite{Fierz:1939ix, Hinterbichler:2011tt} consistently describes the propagation of a massive spin-2 particle in Minkowski spacetime. It represents the unique consistent massive generalization of the linearized theory of gravity, accounting for the correct number of degrees of freedom for massive gravitons. In particular, its kinetic term coincides with that of linearized gravity and reads 
\begin{equation}
\begin{split}
\mathcal{L}_{\text{kin}}^{(\text{flat})}&=\frac{1}{2}\partial_{\alpha}h^{\mu\nu}\partial^{\alpha}h_{\mu\nu}-\partial_{\alpha}h^{\mu\nu}\partial_{\nu}h^{\alpha}{}_{\mu}+\\&+\partial_{\mu}h^{\mu\nu}\partial_{\nu}h-\frac{1}{2}\partial_{\mu}h\partial^{\mu}h,
\end{split}
\label{eq_PF-kin-lagr-flat}
\end{equation}
where $h_{\mu\nu}$ is proportional to the metric perturbation according to $\eta_{\mu\nu}\to \eta_{\mu\nu}+\frac{2}{\overline{M}_{\text{Pl}}}h_{\mu\nu}$, with $\overline{M}_{\text{Pl}}$ the reduced Planck mass and $\eta_{\mu\nu}$ the Minkowski metric\footnote{In this work, we adopt the mostly-minus signature convention, namely $(+---)$.}. Eq.~\eqref{eq_PF-kin-lagr-flat} describes a free massless spin-2 particle in flat spacetime and corresponds to the Lagrangian of linearized gravity. It is invariant under the field transformation $h_{\mu\nu}\to h_{\mu\nu}+\partial_{\mu}\xi_{\nu}+\partial_{\nu}\xi_{\mu}$, associated with the coordinate change $x^{\mu}\to x^{\mu}+\xi^{\mu}(x)$. The corresponding gauge symmetry reduces the number of propagating degrees of freedom to 2, consistently with the two physical helicity states $\lambda=\pm 2$.

When a mass $m\neq 0$ is introduced, the number of physical degrees of freedom increases from 2 to 5, corresponding to the helicity states $\lambda=0,\pm 1,\pm 2$ \cite{Fierz:1939ix, Hinterbichler:2011tt}. Accordingly, gauge invariance is broken by adding to Eq.~\eqref{eq_PF-kin-lagr-flat} the following quadratic term in the field:
\begin{equation}
\mathcal{L}_{\text{mass}}^{(\text{flat})}=-\frac{1}{2}m^2\left(h^{\mu\nu}h_{\mu\nu}-h^2\right).
\label{eq_PF-mass-lagr-flat}
\end{equation}
In principle, the most general quadratic term in the field is a linear combination of $h^{\mu\nu}h_{\mu\nu}$ and $h^2$, with undetermined coefficients $A$ and $B$, respectively. However, only the combination $A=-B$ guarantees the correct counting of degrees of freedom, because it gives rise to the transversality and tracelessness conditions, that is, $\partial_{\mu}h^{\mu\nu}=0$ and $h=0$, respectively. Specifically, of the 10 independent components of a symmetric tensor field, the transversality and tracelessness conditions eliminate 4 and 1, respectively, yielding the expected five degrees of freedom. Further, choosing $A=-\frac{1}{2}m^2$, we obtain the equations of motion
\begin{equation}
\Box h_{\mu\nu}+m^2h_{\mu\nu}=0,
\label{eq_EOM-hmunu-flat}
\end{equation}
corresponding to a massive Klein-Gordon equation for each component of the tensor field. The full Pauli-Fierz Lagrangian in flat spacetime is thus given by
\begin{equation}
\mathcal{L}_{\text{PF}}^{(\text{flat})}=\mathcal{L}_{\text{kin}}^{(\text{flat})}+\mathcal{L}_{\text{mass}}^{(\text{flat})},
\label{eq_PF-lagr-total}
\end{equation}
and describes the propagation of a free graviton of mass $m$ in flat spacetime.

\section{Scalar particle production from gravitons in flat spacetime}{\label{flat-production}}

As a benchmark, we study the production of scalar particles from massive gravitons in flat spacetime. To do so, we consider a real scalar field $\phi$ and denote by $\mathcal{L}_{\phi}^{(\text{flat})}$ its free Lagrangian density in Minkowski spacetime. When the flat metric is perturbed according to $\eta_{\mu\nu}\to \eta_{\mu\nu}+\frac{2}{\overline{M}_{\text{Pl}}}h_{\mu\nu}$, the perturbative expansion of the scalar field Lagrangian yields the following contributions.
\begin{itemize}
\item[-] At zeroth order, we recover the free real scalar field Lagrangian in flat spacetime, $\mathcal{L}_{\phi}^{(\text{flat})}$.
\item[–] At first order, a scalar-tensor interaction arises, described by the Lagrangian density
\begin{equation}
\mathcal{L}_{\text{int}}^{(\text{flat})}=-\frac{1}{\overline{M}_{\text{Pl}}}T_{\mu\nu}^{(0)}h^{\mu\nu}.
\label{eq_INT-lagr-flat}
\end{equation}
Here, $T_{\mu\nu}^{(0)}$ is the energy-momentum tensor of the free scalar field, computed with respect to the background metric $\eta_{\mu\nu}$.
\item[-] In this work, we neglect second  and higher order interactions.
\end{itemize}
Accordingly, the full Lagrangian describing minimally\footnote{Here, we refer to the coupling as a minimal interaction because it emerges naturally from the expansion of the minimally coupled scalar field Lagrangian around the background metric.} interacting tensor and scalar fields in flat spacetime reads
\begin{equation}
\mathcal{L}_{(\text{flat})}=\mathcal{L}_{\text{PF}}^{(\text{flat})}+\mathcal{L}_{\phi}^{(\text{flat})}+\mathcal{L}_{\text{int}}^{(\text{flat})}.
\label{eq_full-lagr-flat}
\end{equation}

\subsection{Field quantization in flat spacetime}

We compute the number density of produced particles in the process $h\to \phi\phi$ by evaluating the corresponding transition amplitude. For this purpose, we quantize both the tensor and the scalar fields, adopting a fully quantum approach. Although the two fields interact, we can exploit the perturbative nature of their coupling to quantize them separately. Indeed, our full Lagrangian in Eq.~\eqref{eq_full-lagr-flat} is obtained from a perturbative expansion around $\eta_{\mu\nu}$ in a quantity proportional to $\frac{h_{\mu\nu}}{M_{\text{Pl}}}$. The perturbative treatment requires $\left|\frac{h}{M_{\text{Pl}}}\right|\ll 1$, ensuring that the interaction Lagrangian can be treated within perturbation theory. Under this assumption, we quantize the tensor and scalar fields as free fields. The amplitude of the process $h\to \phi\phi$ can then be computed within the interaction picture, using the free quantum fields and the $\mathcal{S}-$matrix expanded up to first order in the interaction Lagrangian.

First, we consider the tensor field. By virtue of Eq.~\eqref{eq_EOM-hmunu-flat}, each component of the tensor field obeys the massive Klein-Gordon equation. Accordingly, the general mode solution reads $h_{\mu\nu}\sim\varepsilon^{(\lambda)}_{\mu\nu}({\bf k})e^{-ik\cdot x}$, where $\varepsilon_{\mu\nu}^{(\lambda)}$ is the polarization tensor. Promoting the field to an operator, such that $h_{\mu\nu}\rightarrow\hat h_{\mu\nu}$, we obtain
\begin{equation}
\hat h_{\mu\nu}(t,\mathbf{x})=\sum_{\lambda=-2}^2 \int \frac{d^3k}{(2\pi)^{3/2}}\left[\hat{a}_\lambda(\mathbf{k})\varepsilon_{\mu\nu}^{(\lambda)}(\mathbf{k})\frac{e^{-ik\cdot x}}{\sqrt{2\omega_{\mathbf{k}}}} + \text{h.c.}\right],
\label{eq_h-quantum-flat}
\end{equation}
where $\hat{a}_\lambda$ (and its Hermitian conjugate) are the annihilation (and creation) operators, satisfying the canonical commutation relations $[\hat{a}_\lambda(\mathbf{k}),\hat{a}_{\lambda'}^\dagger(\mathbf{k}')]
=
\delta_{\lambda\lambda'}\delta^{(3)}(\mathbf{k}-\mathbf{k}')$.

The transversality and tracelessness conditions on the polarization tensors imply $k^\mu \varepsilon_{\mu\nu}^{(\lambda)}({\bf k})=0$ and $\eta^{\mu\nu}\varepsilon_{\mu\nu}^{(\lambda)}=0$, respectively. In addition, they satisfy the orthonormality condition,
\begin{equation}
\varepsilon_{\mu\nu}^{(\lambda)}(\mathbf{k})\,\varepsilon^{(\lambda')\,\mu\nu *}(\mathbf{k})=\delta_{\lambda\lambda'},
\label{eq_ortho-epsilon-flat}
\end{equation}
and the completeness relation,
\begin{equation}
\sum_{\lambda=-2}^2 \varepsilon_{\mu\nu}^{(\lambda)}(\mathbf{k})\,\varepsilon_{\alpha\beta}^{(\lambda)*}(\mathbf{k})
=\mathcal{P}_{\mu\nu,\alpha\beta}(k),
\label{eq_complete-epsilon-flat}
\end{equation}
where the spin-2 projector $\mathcal{P}_{\mu\nu,\alpha\beta}(k)$ is defined as
\begin{equation}
\begin{split}
\mathcal{P}_{\mu\nu,\alpha\beta}(k)&\equiv\frac12\left[\Pi_{\mu\alpha}(k)\Pi_{\nu\beta}(k)+\Pi_{\mu\beta}(k)\Pi_{\nu\alpha}(k)\right]+\\&-\frac13
\Pi_{\mu\nu}(k)\Pi_{\alpha\beta}(k),
\end{split}
\label{eq_projector-flat}
\end{equation}
with $\Pi_{\mu\nu}(k)\equiv \eta_{\mu\nu}-\frac{k_\mu k_\nu}{m^2}$. Analogously, canonical quantization of a free real scalar field in flat spacetime yields
\begin{equation}
\hat{\phi}(t,{\bf x})=\int\frac{d^3k}{(2\pi)^{3/2}}\left[\hat{b}({\bf k})\frac{e^{-ik\cdot x}}{\sqrt{2\omega_{\bf k}}}+\text{h.c.}\right],
\label{eq_phi-quantum-flat}
\end{equation}
with $\left[\hat{b}({\bf k}),\hat{b}^{\dagger}({\bf k'})\right]=\delta^{(3)}({\bf k}-{\bf k'})$.

\subsection{Calculation of the decay amplitude}

Following the standard convention, we write the transition amplitude as
\begin{equation}
\begin{split}
\braket{\phi({\bf q_1})\phi({\bf q_2})|\hat{\mathcal{S}}|h({\bf p},\lambda)}&=i(2\pi)^4\delta^{(4)}(q_1+q_2-p)\times \\&\times \mathcal{M}_{\lambda}(q_1,q_2,p),
\end{split}
\label{eq_amplitude-flat}
\end{equation}
where we obtain
\begin{equation}
\mathcal{M}_{\lambda}(q_1,q_2,p)\equiv \frac{2}{\overline{M}_{\text{Pl}}}q_1^{\mu}q_2^{\nu}\epsilon^{(\lambda)}_{\mu\nu}({\bf p}).
\label{eq_M-flat}
\end{equation}
The amplitude $\mathcal{M}$ is a Lorentz scalar, and its squared modulus, averaged over the five helicity states, provides the quantity entering the calculation of the decay rate for the process $h\to \phi\phi$. We also include a symmetry factor of $1/2$ to account for the identical particles in the final state. We obtain\footnote{The explicit calculations can be found in Appendix \ref{app_flat-calculation}.}
\begin{equation}
\begin{split}
\frac{1}{2}&\left[\frac{1}{5}\sum_{\lambda=-2}^2\left|\mathcal{M}_{\lambda}(q_1,q_2,p)\right|^2\right]=\frac{\left(m^2-4m^2_{\phi}\right)^2}{60\overline{M}^2_{\text{Pl}}}.
\end{split}
\label{eq_sum-over-helicities-flat}
\end{equation}
The decay rate for a generic process $a\to bc$ is defined as
\begin{equation}
\Gamma\equiv \frac{\sqrt{\lambda(m^2_a,m^2_b,m^2_c)}}{16\pi m^3}\left|\mathcal{M}_{a\to bc}\right|^2,
\label{eq_decay-rate-def}
\end{equation}
where $\left|\mathcal{M}_{a\to bc}\right|^2$ in our case is given by Eq.~\eqref{eq_sum-over-helicities-flat} and $\lambda(a,b,c)$ is the Källén function, defined as
\begin{equation}
\lambda(a,b,c)\equiv a^2+b^2+c^2-2ab-2ac-2bc.
\label{eq_Kallen}
\end{equation}
For the process $h\to\phi\phi$, we thus obtain the decay rate in units of the reduced Planck mass,
\begin{equation}
\begin{split}
\frac{\Gamma}{\overline{M}_{\text{Pl}}}=\frac{1}{960\pi}\left(\frac{m}{\overline{M}_{\text{Pl}}}\right)^3\left[1-\left(\frac{2m_{\phi}}{m}\right)^2\right]^{5/2}.
\end{split}
\label{eq_decay-rate}
\end{equation}
The decay is kinematically allowed if and only if the mass of the scalar particles satisfies $m_{\phi}<\frac{m}{2}$. Defining $\mu=\frac{m}{\overline{M}_{\text{Pl}}}$ and $\alpha=\frac{2m_{\phi}}{m}$, we have
\begin{equation}
\frac{\Gamma}{\overline{M}_{\text{Pl}}}=\frac{\mu^3\left(1-\alpha^2\right)^{5/2}}{960\pi}.
\label{eq_final-decay-rate}
\end{equation}
Flat spacetime does not represent a realistic cosmological background. However, in conformally flat spacetime, the Minkowski metric may provide a suitable approximation whenever the scale factor varies negligibly over the characteristic timescale of the process under consideration. Accordingly, the decay rate should be much greater than the Hubble rate. During inflation, $H=H_I$. If the decay rate satisfies $\Gamma\gg H_I$, the scale factor varies negligibly over the characteristic decay timescale. Under this condition, the effects of cosmic expansion over the graviton lifetime can be neglected, provided that curvature corrections to the local decay process are also sufficiently small. Using Eq.~\eqref{eq_final-decay-rate}, the condition $\Gamma\gg H_I$ yields
\begin{equation}
\begin{split}
\alpha\ll \sqrt{1-\left[\frac{960\pi}{\mu^3}\left(\frac{H_I}{
\overline{M}_{\text{Pl}}}\right)\right]^{2/5}}.
\end{split}
\label{eq_comparison-Gamma-H}
\end{equation}
Whenever it is real, the right-hand side of Eq.~\eqref{eq_comparison-Gamma-H} is smaller than unity, consistently with the kinematic condition for the decay, namely $\alpha<1$. Requiring the argument of the square root to be nonnegative, we obtain
\begin{equation}
\mu\ge \left[960\pi\left(\frac{H_I}{
\overline{M}_{\text{Pl}}}\right)\right]^\frac13\simeq 0.422,
\label{eq_min-mu}
\end{equation}
where we use $\frac{H_I}{\overline{M}_\text{Pl}}\simeq 2.50\times 10^{-5}$ \cite{Planck:2018jri}. Accordingly, we find $\frac{m}{H_I}\ge 0.422\left(\frac{H_I}{\overline{M}_\text{Pl}}\right)^{-1}\simeq 1.69\times 10^4$, corresponding to graviton masses well within the super-massive regime\footnote{We will refer to the super-massive regime as the mass region with $m^2> \frac{9H_I^2}{4}$.}. Therefore, during inflation, the production process may be approximated as occurring in a static universe only when very heavy gravitons are involved. Remarkably, this condition is necessary but not sufficient in order to guarantee the validity of the Minkowski approximation. However, in this regime, we will show that particle production is highly suppressed, as shown in Sec. \ref{subsupermassive}. Consequently, a generalization to curved spacetime is necessary to describe particle production during inflation.

\begin{figure}
\includegraphics[width=0.48\textwidth]{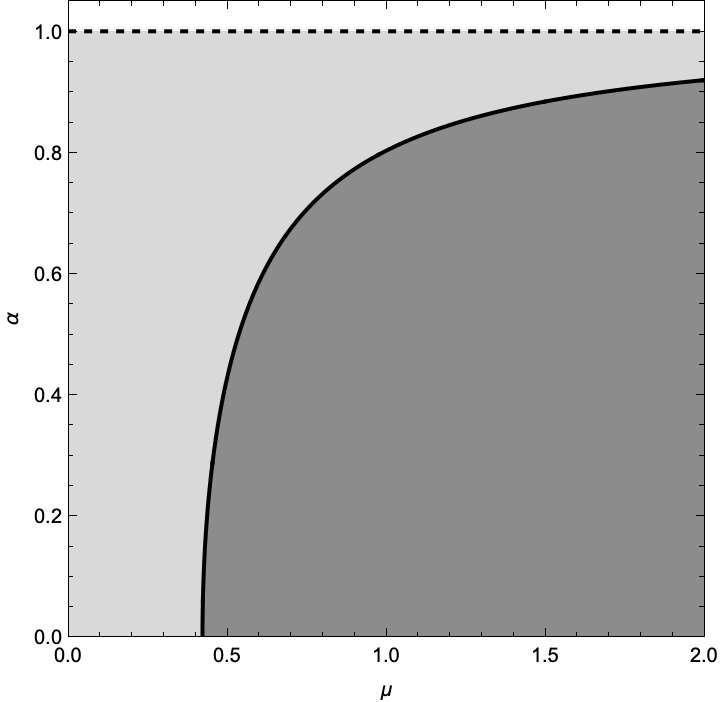}
\caption{Regions of the plane $(\mu-\alpha)$ corresponding to $\Gamma>H_I$ (dark gray region), $\Gamma<H_I$ (light gray region), $\Gamma=H_I$ (black curve), and $\alpha>1$ (white region).}
\label{fig_Minkowski-plot}
\end{figure}

In Fig.~\ref{fig_Minkowski-plot}, we show the regions of the plane $(\mu-\alpha)$ in which the Minkowski approximation is applicable. This approximation is valid as long as $\Gamma\gg H_I$, corresponding to a portion of the dark gray region. Conversely, in the light gray region, where $\Gamma<H_I$, the Minkowski approximation is no longer valid. The black curve separating the two regions corresponds to $\Gamma=H_I$. In particular, this curve is defined for $\mu\ge 0.422$, as specified in Eq.~\eqref{eq_min-mu}, corresponding to graviton masses well within the super-massive regime. Finally, the white region, delimited by the dashed black line, corresponds to masses for which the decay is kinematically forbidden.

\section{The Pauli-Fierz theory in curved spacetime}{\label{Pauli-Fierz-curved}}

In this work, we investigate the production of scalar particles from massive gravitons during inflation, extending the massless case examined in Ref. \cite{Dubbini:2026kzg}. This requires going beyond the Minkowski treatment discussed in Sec. \ref{flat-production}, which does not generally provide a realistic cosmological background. Since the universe undergoes accelerated expansion during inflation, we generalize our treatment to curved spacetime.

To do so, we consider a conformally flat universe, described by the metric tensor $g_{\mu\nu}=a^2(\eta)\eta_{\mu\nu}$, with $\eta$ the conformal time, replacing the Minkowski metric $\eta_{\mu\nu}$. We model the inflationary epoch with a de Sitter phase, during which the scale factor reads $a(\eta)=-\frac{1}{H_I\eta}$, with $H_I$ the Hubble parameter during inflation. Specifically, we take $\frac{H_I}{\overline{M}_{\text{Pl}}}\simeq 2.50\times 10^{-5}$, in agreement with Planck data \cite{Planck:2018jri}.

We consider the inflationary epoch extending from $\eta_{\text{i}}$ to $\eta_{\text{f}}$. The corresponding values are determined from the pivot scale $k_*\simeq 3.15\times 10^{-40}\text{ GeV}$, the number of e-folds after which the pivot scale exits the horizon, $N_*=10$, and the total number of e-folds, $N_{\text{f}}=60$. These parameters yield $\eta_{\text{i}}\simeq -6.99\times 10^{43}\text{ GeV}^{-1}$ and $\eta_{\text{f}}\simeq -6.12\times 10^{17}\text{ GeV}^{-1}$. Hence, the scales crossing the Hubble horizon at the beginning and at the end of inflation are, respectively, $k_{\text{i}}=-\frac{1}{\eta_{\text{i}}}\simeq 1.43\times 10^{-44}\text{ GeV}$ and $k_{\text{f}}=-\frac{1}{\eta_{\text{f}}}\simeq 1.63\times 10^{-18}\text{ GeV}$.

To describe the propagation of a massive spin-2 particle on a curved background, one might generalize Eq.~\eqref{eq_PF-lagr-total} by replacing ordinary derivatives with covariant derivatives, $\partial_{\mu}\to \nabla_{\mu}$, and the Minkowski metric with the curved metric, $\eta_{\mu\nu}\to g_{\mu\nu}=a^2\eta_{\mu\nu}$. We denote the obtained kinetic term by $\mathcal{L}_\text{kin}^{(\text{curved})}$. However, this approach has been shown to be inconsistent \cite{Buchbinder:1999ar, Deser:2006sq, PhysRevD.90.123013, Fecit:2023kah, Farolfi:2025knq}, and the kinetic term $\mathcal{L}_\text{kin}^{(\text{curved})}$ alone is insufficient.
\begin{itemize}
\item[-] Taking the covariant divergence and the trace of the equations of motion, one can recover a generalized divergence condition, but not the tracelessness condition. Consequently, the theory appears to propagate one additional degree of freedom with respect to a massive spin-2 field.
\item[-] From the point of view of gauge invariance, the massless Pauli-Fierz Lagrangian should be invariant under the field transformation $h_{\mu\nu}\to h_{\mu\nu}+\nabla_{\mu}\xi_{\nu}+\nabla_{\nu}\xi_{\mu}$, corresponding to the coordinate transformation $x^{\mu}\to x^{\mu}+\xi^{\mu}(x)$. However, without additional corrections, the massless part of $\mathcal{L}_\text{kin}^{(\text{curved})}$ would not exhibit this symmetry and would thus propagate more than the two physical degrees of freedom.
\end{itemize}
The theory can be generalized only on an Einstein background, for which $R_{\mu\nu}=\lambda g_{\mu\nu}\implies R=4\lambda$, with $\lambda$ a constant. The de Sitter spacetime adopted to describe inflation is an Einstein spacetime with $\lambda=-3H_I^2$. Therefore, the Pauli-Fierz Lagrangian can be  formulated on this spacetime background, preserving gauge invariance in the massless sector and, consequently, ensuring the correct number of propagating degrees of freedom. The generalization procedure consists of the following steps.
\begin{itemize}
\item[-] The mass term in the Pauli-Fierz Lagrangian, given by Eq.~\eqref{eq_PF-mass-lagr-flat}, remains unaltered in form and is now written with respect to the conformally flat metric, yielding
\begin{equation}
\begin{split}
\mathcal{L}_{\text{mass}}^{(\text{flat})}\to\mathcal{L}_{\text{mass}}^{(\text{curved})}=\sqrt{-g}&\Bigg[-\frac{1}{2}m^2\left(h^{\mu\nu}h_{\mu\nu}-h^2\right)\Bigg].
\end{split}
\label{eq_PF-mass-lagr-curved}
\end{equation}
\item[-] The kinetic term in the Pauli-Fierz Lagrangian, given by Eq.~\eqref{eq_PF-kin-lagr-flat}, is obtained by replacing ordinary derivatives with covariant derivatives and the Minkowski metric with the curved metric, yielding
\begin{equation}
\begin{split}
\mathcal{L}_{\text{kin}}^{(\text{flat})}&\to\mathcal{L}_{\text{kin}}^{(\text{curved})}=\sqrt{-g}\Bigg[\frac{1}{2}\nabla_{\alpha}h^{\mu\nu}\nabla^{\alpha}h_{\mu\nu}+\\&-\nabla_{\alpha}h^{\mu\nu}\nabla_{\nu}h^{\alpha}{}_{\mu}+\nabla_{\mu}h^{\mu\nu}\nabla_{\nu}h-\frac{1}{2}\nabla_{\mu}h\nabla^{\mu}h\Bigg].
\end{split}
\label{eq_PF-kin-lagr-curved}
\end{equation}
However, as already discussed, $\mathcal{L}_{\text{kin}}^{(\text{curved})}$ is not gauge-invariant.
\item[-] To restore this gauge symmetry, we need to include an additional term proportional to the scalar curvature. In particular, only a restricted subset of nonminimal terms involving the scalar curvature is required, yielding the Pauli-Fierz Lagrangian in curved spacetime \cite{Buchbinder:1999ar, PhysRevD.80.104031, Deser:2001pe, deRham:2012kf}:
\begin{equation}
\mathcal{L}_{\text{PF}}^{(\text{flat})}\to \mathcal{L}_{\text{PF}}^{(\text{dS})}=\mathcal{L}_{\text{kin}}^{(\text{dS})}+\mathcal{L}_{\text{mass}}^{(\text{dS})}-\sqrt{-g}\left(h^{\mu\nu}h_{\mu\nu}-\frac{h^2}{2}\right)\frac{R}{4}.
\label{eq_PF-lagr-curved}
\end{equation}
\end{itemize}
We emphasize that, in an Einstein spacetime, the Lagrangian density in Eq.~\eqref{eq_PF-lagr-curved} guarantees the correct number of degrees of freedom for both $m=0$ and $m\neq 0$, preserving gauge symmetry in the former case and yielding the transversality and tracelessness conditions in the latter \cite{Buchbinder:1999ar, Deser:2006sq, PhysRevD.80.104031, Deser:2001pe, deRham:2012kf}. This requirement explains why the generalization is restricted to Einstein spacetimes.

As in flat spacetime, we solve the equations of motion for both the tensor and scalar fields, neglecting their interaction, and subsequently compute the amplitude at first order in perturbation theory within the interaction picture. In particular, using the transversality and tracelessness conditions, the equations of motion of the tensor field reduce to
\begin{equation}
\nabla^2h_{\alpha\beta}+\left(m^2+2H_I^2\right)h_{\alpha\beta}=0.
\label{eq_EOM-h-curved}
\end{equation}
Expanding the Laplacian on a de Sitter background, we obtain the Euler-Lagrange equations for $h_{00}$, $h_{0i}$ and $h_{ij}$,
\begin{subequations}
\begin{align}
&\Box h_{00}+2\mathcal{H}h'_{00}
+\left[a^2\left(m^2+2H_I^2\right)-2\mathcal{H}^2\right]h_{00}=0,
\label{eq_EOM-h00-massive}\\
&\Box h_{0i}
+\left[a^2\left(m^2+2H_I^2\right)-4\mathcal{H}^2\right]h_{0i}
=-2\mathcal{H}\partial_i h_{00},
\label{eq_EOM-h0i-massive}\\
&\Box h_{ij}-2\mathcal{H}h'_{ij}
+\left[a^2\left(m^2+2H_I^2\right)-4\mathcal{H}^2\right]h_{ij}=\notag \\&\quad \quad \quad =2\mathcal{H}^2\delta_{ij}h_{00}
-2\mathcal{H}\left(\partial_i h_{0j}+\partial_j h_{0i}\right),
\label{eq_EOM-hij-massive}
\end{align}
\end{subequations}
respectively, where $\mathcal{H}=-\frac{1}{\eta}=aH_I$ is the conformal Hubble parameter. In addition, the explicit form of the transversality and tracelessness conditions in curved spacetime reads
\begin{subequations}
\begin{align}
&\nabla^{\mu}h_{\mu\nu}=0\implies \begin{cases}
h'_{00}+2\mathcal{H}h_{00}=\partial_jh_{0j} & \nu = 0\\ h'_{0i}+2\mathcal{H}h_{0i}=\partial_jh_{ij} & \nu = i
\end{cases},
\label{eq_transv-explicit}\\
&h=0\implies h_{00}=\delta^{ij}h_{ij}.
\label{eq_tracelessness-explicit}
\end{align}
\end{subequations}

\subsection{Scalar-vector-tensor decomposition}{\label{SVT}}

We solve the equations by employing the SVT decomposition of $h_{\mu\nu}$, which separates the tensor field into irreducible scalar, transverse vector, and transverse-traceless tensor components \cite{Mukhanov:1990me}. In particular, in momentum space, we have
\begin{subequations}
\begin{align}
    &h_{00}(\eta,{\bf x})\sim A_{\bf k}(\eta)e^{i{\bf k}\cdot{\bf x}},
\label{eq_h00-SVT}\\
&h_{0i}(\eta,{\bf x})\sim \left[ik_iB_{\bf k}(\eta)+\sum_{\lambda=\pm 1}\epsilon_i^{(\lambda)}({\bf k})V_{\bf k}^{(\lambda)}(\eta)\right]e^{i{\bf k}\cdot{\bf x}},
\label{eq_h0i-SVT}\\
&h_{ij}(\eta,\mathbf{x})\sim\Bigg[\delta_{ij}\psi_{\bf k}(\eta)-k_i k_j E_{\bf k}(\eta)+\sum_{\lambda=\pm2}
\epsilon_{ij}^{(\lambda)}(\mathbf{k})h_{\bf k}^{(\lambda)}(\eta)\notag\\&+ik_i\sum_{\lambda=\pm1}\epsilon_j^{(\lambda)}(\mathbf{k})F_{\bf k}^{(\lambda)}(\eta)
+ik_j\sum_{\lambda=\pm1}\epsilon_i^{(\lambda)}(\mathbf{k})F_{\bf k}^{(\lambda)}(\eta)\Bigg]e^{i{\bf k}\cdot{\bf x}}.
\label{eq_hij-SVT}
\end{align}
\end{subequations}
The polarization vectors $\epsilon_{i}^{(\lambda)}({\bf k})$ satisfy the following relations:
\begin{subequations}
\begin{align}
&k_i\epsilon_i^{(\lambda)}({\bf k})=0&&\text{(transversality)},
\label{eq_propr-transv-pol-vect}\\
&\epsilon_i^{(\lambda)}({\bf k})\epsilon_i^{(\lambda')*}({\bf k})=\delta_{\lambda\lambda'}&&\text{(orthonormality)},
\label{eq_propr-ortho-pol-vect}\\
&\sum_{\lambda=\pm 1}\epsilon_i^{(\lambda)}({\bf k})\epsilon_j^{(\lambda)*}({\bf k})=\Pi_{ij}({\bf k})&&\text{(completeness)},
\label{eq_propr-compl-pol-vect}
\end{align}
\end{subequations}
with $\Pi_{ij}({\bf k})\equiv \delta_{ij}-\frac{k_ik_j}{|{\bf k}|^2}$. Notice that $\Pi_{ij}$ cannot be obtained from $\Pi_{\mu\nu}$ defined in Sec. \ref{flat-production} simply by replacing the Greek indices with the Latin ones, since the two projectors are distinct.

The polarization tensors $\epsilon_{ij}^{(\lambda)}({\bf k})$ are symmetric and satisfy the following relations:
\begin{subequations}
\begin{align}
&k_i\epsilon_{ij}^{(\lambda)}({\bf k})=k_j\epsilon_{ij}^{(\lambda)}({\bf k})=0&&\text{(transversality)},
\label{eq_propr-transv-pol-tens}\\
&\delta_{ij}\epsilon_{ij}^{(\lambda)}({\bf k})=0&&\text{(tracelessness)},
\label{eq_propr-trace-pol-tens}\\
&\epsilon_{ij}^{(\lambda)}({\bf k})\epsilon_{ij}^{(\lambda')*}({\bf k})=\delta_{\lambda\lambda'}&&\text{(orthonormality)},
\label{eq_propr-ortho-pol-tens}\\
&\sum_{\lambda=\pm 2}\epsilon_{ij}^{(\lambda)}({\bf k})\epsilon_{lm}^{(\lambda)*}({\bf k})=P_{ij,lm}({\bf k})&&\text{(completeness)},
\label{eq_propr-compl-pol-tens}
\end{align}
\end{subequations}
with the projector defined as
\begin{equation}
\begin{split}
P_{ij,lm}({\bf k})\!\equiv \frac{\!\Pi_{il}({\bf k})\Pi_{jm}({\bf k})\!+\!\Pi_{im}({\bf k})\Pi_{jl}({\bf k})\!-\!\Pi_{ij}({\bf k})\Pi_{lm}({\bf k})}{2}.
\end{split}
\label{eq_projector-massive}
\end{equation}
Accordingly, we identify $A_{\bf k}$, $B_{\bf k}$, $\psi_{\bf k}$ and $E_{\bf k}$ as the scalar modes, $V_{\bf k}$ and $F_{\bf k}$ as the transverse vector modes and $h_{\bf k}$ as the unique transverse-traceless tensor mode. Equations~\eqref{eq_EOM-h00-massive}-\eqref{eq_EOM-hij-massive} determine the equations of motion for these modes.

First, we consider Eq.~\eqref{eq_EOM-h00-massive} for $h_{00}$. Defining $\tilde{A}_{\bf k}\equiv aA_{\bf k}$, Eq.~\eqref{eq_EOM-h00-massive} gives the equation for $\tilde{A}_{\bf k}$,
\begin{equation}
\tilde{A}_{\bf k}''+\left[k^2-\frac{\nu^2-\frac{1}{4}}{\eta^2}\right]\tilde{A}_{\bf k}=0,\quad \text{with}\quad \nu=\sqrt{\frac{9}{4}-\frac{m^2}{H_I^2}}.
\label{eq_EOM-Atilde}
\end{equation}
Assuming Bunch-Davies initial conditions \cite{Bunch:1978yq} in Eq.~\eqref{eq_EOM-Atilde}, for $A_{\bf k}$ we find
\begin{equation}
A_{\bf k}(\eta)=\frac{1}{a(\eta)}\frac{\sqrt\pi}{2}e^{i\frac{\pi}{2}\left(\nu+\frac{1}{2}\right)}\sqrt{-\eta}H^{(1)}_{\nu}(-k\eta),
\label{eq_A-sol-massive}
\end{equation}
where $H^{(1)}_{\nu}(-k\eta)$ is the Hankel function of the first kind and order $\nu$ with argument $-k\eta$.

Next, we consider Eq.~\eqref{eq_EOM-h0i-massive} for $h_{0i}$. As $h_{0i}$ contains both scalar and vector modes, Eq.~\eqref{eq_EOM-h0i-massive} yields two equations for $B_{\bf k}$ and $V_{\bf k}$:
\begin{subequations}
\begin{align}
&B_{\bf k}''+\left(k^2-\frac{\nu^2-\frac{1}{4}}{\eta^2}\right)B_{\bf k}=-2\mathcal{H}A_{\bf k},
\label{eq_EOM-B}\\
&V_{\bf k}^{(\lambda)}{''}+\left(k^2-\frac{\nu^2-\frac{1}{4}}{\eta^2}\right)V_{\bf k}^{(\lambda)}=0
\label{eq_EOM-V}.
\end{align}
\end{subequations}
Considering Bunch-Davies initial conditions, Eq.~\eqref{eq_EOM-V} gives
\begin{equation}
V_{\bf k}^{(\lambda)}(\eta)=\frac{\sqrt\pi}{2}e^{i\frac{\pi}{2}\left(\nu+\frac{1}{2}\right)}\sqrt{-\eta}H^{(1)}_{\nu}(-k\eta).
\label{eq_V-sol-massive}
\end{equation}
For $B_{\bf k}$, Bunch-Davies initial conditions cannot be imposed, as the equation has a source term. However, expanding the 0-component of Eq.~\eqref{eq_transv-explicit} in Fourier modes yields
\begin{equation}
A_k'+2\mathcal{H}A_k=-k^2B_k,
\label{eq_0-transv-Fourier}
\end{equation}
which provides a constraint enabling us to determine $B_{\bf k}$ without solving Eq.~\eqref{eq_EOM-B}. Consequently, we obtain
\begin{equation}
B_{\bf k}(\eta)\!=\!\frac{\sqrt{\pi}}{2ak}e^{i\frac{\pi}{2}(\nu+\frac{1}{2})}\!\sqrt{\!-\eta}\!\left[\!H_{\nu-1}^{(1)}(-k\eta)\!+\!\frac{\nu\!+\!1/2}{k\eta}H_\nu^{(1)}(-k\eta)\!\right],
\label{eq_B-sol-massive}
\end{equation}
which also satisfies Eq.~\eqref{eq_EOM-B}.

Finally, we consider Eq.~\eqref{eq_EOM-hij-massive}. As $h_{ij}$ contains scalar, vector and tensor modes, Eq.~\eqref{eq_EOM-hij-massive} yields an equation for each sector:
\begin{subequations}
\begin{align}
&\delta_{ij}\psi_{\bf k}''-k_ik_jE_{\bf k}''-2\mathcal{H}\left(\delta_{ij}\psi_{\bf k}'-k_ik_jE_{\bf k}'\right)\notag\\&\quad +\left[k^2-\frac{\nu^2-\frac{1}{4}}{\eta^2}\right]\left(\delta_{ij}\psi_{\bf k}-k_ik_jE_{\bf k}\right)\notag\\&\quad \quad =2\mathcal{H}^2\delta_{ij}A_{\bf k}+4\mathcal{H}k_ik_jB_{\bf k}&&(\text{scalar sector}),
\label{eq_scalar-sector-hij}\\
&F_{\bf k}^{(\lambda)}{''}\!\!-2\mathcal{H}F_{\bf k}^{(\lambda)}{'}\!+\!\left[k^2-\frac{\nu^2-\frac{1}{4}}{\eta^2}\right]F_{\bf k}^{(\lambda)}\notag\\&\quad =-2\mathcal{H}V_{\bf k}^{(\lambda)}&& (\text{vector sector}),
\label{eq_vector-sector-hij}\\
&h_{{\bf k}}^{(\lambda)}{''}\!\!-2\mathcal{H}h_{\bf k}^{(\lambda)}{'}\!+\!\left[k^2-\frac{\nu^2-\frac{1}{4}}{\eta^2}\right]h_{\bf k}^{(\lambda)}=0&&(\text{tensor sector}).
\label{eq_tensor-sector-hij}
\end{align}
\end{subequations}
In addition, Eq.~\eqref{eq_scalar-sector-hij} can be separated into two equations, one for $\psi_{\bf k}$ and another for $E_{\bf k}$:
\begin{subequations}
\begin{align}
&\psi_{\bf k}''-2\mathcal{H}\psi_{\bf k}'+\left(k^2-\frac{\nu^2-\frac{1}{4}}{\eta^2}\right)\psi_{\bf k}=2\mathcal{H}^2A_{\bf k},
\label{eq_EOM-psi}\\
&E_{\bf k}''-2\mathcal{H}E_{\bf k}'+\left(k^2-\frac{\nu^2-\frac{1}{4}}{\eta^2}\right)E_{\bf k}=-4\mathcal{H}B_{\bf k}.
\label{eq_EOM-E}
\end{align}
\end{subequations}
Similarly, the $i$-component of Eq.~\eqref{eq_transv-explicit} yields two constraints for the scalar and vector sectors:
\begin{subequations}
\begin{align}
&B_k'+2\mathcal{H}B_k=\psi_k-k^2E_k&&(\text{scalar sector}),
\label{eq_i-transv-scalar}\\
&V_k^{(\lambda)}{'}+2\mathcal{H}V_k^{(\lambda)}=-k^2F_k^{(\lambda)}&&(\text{vector sector}).
\label{eq_i-transv-vector}
\end{align}
\end{subequations}
In particular, Eq.~\eqref{eq_i-transv-vector} yields
\begin{equation}
F_k^{(\lambda)}\!(\eta)\!=\!\!\frac{\sqrt{\pi}}{2k}e^{i\frac{\pi}{2}(\nu+\frac{1}{2})}\!\sqrt{\!-\eta}\!\left[\!H_{\nu-1}^{(1)}(-k\eta)\!+\!\frac{\nu\!+\!3/2}{k\eta}H_\nu^{(1)}(-k\eta)\!\right],
\label{eq_F-sol-massive}
\end{equation}
which also satisfies Eq.~\eqref{eq_vector-sector-hij}.

Further, Eq.~\eqref{eq_tensor-sector-hij} can be solved by introducing $\tilde{h}_{\bf k}^{(\lambda)}\equiv \frac{h_{\bf k}^{(\lambda)}}{a}$, yielding
\begin{equation}
h_{\bf k}^{(\lambda)}(\eta)=a(\eta)\frac{\sqrt\pi}{2}e^{i\frac{\pi}{2}\left(\nu+\frac{1}{2}\right)}\sqrt{-\eta}H^{(1)}_{\nu}(-k\eta).
\label{eq_h-sol-massive}
\end{equation}
It remains to solve Eqs.~\eqref{eq_EOM-psi} and \eqref{eq_EOM-E} for the scalar modes $\psi_{\bf k}$ and $E_{\bf k}$, respectively. Both modes can be determined directly from the constraint equations. To do so, we consider the tracelessness condition in Eq.~\eqref{eq_tracelessness-explicit}, written in terms of the modes,
\begin{equation}
A_{\bf k}=3\psi_{\bf k}-k^2E_{\bf k},
\label{eq_tracelessness-modes}
\end{equation}
and Eq.~\eqref{eq_i-transv-scalar}. Combining the two constraints, we obtain
\begin{equation}
\psi_{\bf k}=-\frac{B'_{\bf k}+2\mathcal{H}B_{\bf k}-A_{\bf k}}{2},
\label{eq_psi-sol-general-massive}
\end{equation}
and, consequently,
\begin{equation}
E_{\bf k}=-\frac{3(B'_{\bf k}+2\mathcal{H}B_{\bf k})-A_{\bf k}}{2k^2}.
\label{eq_E-sol-general-massive}
\end{equation}
Hence, we find
\begin{subequations}
\begin{align}
&\psi_{\bf k}(\eta)=a(\eta)\frac{\sqrt{\pi}\sqrt{-\eta}\eta H_I^2}{2k}e^{i\frac{\pi}{2}\left(\nu+\frac{1}{2}\right)}\times \notag \\&\quad \times \left[H^{(1)}_{\nu-1}(-k\eta)+\frac{\left(\nu+\frac32\right)\left(\nu+\frac12\right)}{2k\eta}H^{(1)}_\nu(-k\eta)\right],
\label{eq_psi-sol-massive}\\
&E_{\bf k}(\eta)=\frac{\sqrt{\pi}\sqrt{-\eta}H_I}{2k^3}e^{i\frac{\pi}{2}\left(\nu+\frac{1}{2}\right)}\Bigg[(-k\eta)H_{\nu-2}^{(1)}(-k\eta)+\notag \\& -(2\nu+1)H_{\nu-1}^{(1)}(-k\eta)-\frac{3\left(\nu+\frac12\right)\left(\nu+\frac32\right)}{2k\eta}H_\nu^{(1)}(-k\eta)\Bigg].
\label{eq_E-sol-massive}
\end{align}
\end{subequations}
As expected, the scalar modes $\psi_{\bf k}$ and $E_{\bf k}$ are constrained by $A_{\bf k}$ and $B_{\bf k}$. Further, $B_{\bf k}$ is in turn determined by $A_{\bf k}$, leaving a single independent propagating scalar mode. Similarly, the vector modes $F_{\bf k}^{(\lambda)}$ are determined by $V_{\bf k}^{(\lambda)}$, so that we are left with two independent vector modes.

\subsection{Canonical normalization of scalar and vector modes}{\label{subcanonical-normalization}}

The mode solutions derived above are not all canonically normalized. In particular, the tensor mode solutions in Eq.~\eqref{eq_h-sol-massive} are already canonically normalized\footnote{For more details, see Appendix \ref{app_canonical_quantization}.}, while scalar and vector modes require canonical normalization to determine the correct contributions to the overall particle production. To do so, we rewrite the Pauli-Fierz action in Fourier space using the SVT decomposition and compute the scalar and vector contributions. We obtain
\begin{subequations}
\begin{align}
&\mathcal{S}_\text{PF}^{(S)}=\int d\eta\int \frac{d^3k}{(2\pi)^3}\text{ }\mathcal{C}_S(\eta,{\bf k})\times \\
&\quad \quad \quad \times \Bigg\{\left|E_{\bf k}'(\eta)\right|^2-\Omega^2_E(\eta,{\bf k})\left|E_{\bf k}(\eta)\right|^2\Bigg\},
\label{eq_scalar_action_Fourier}\\
&\mathcal{S}_\text{PF}^{(V)}=\int d\eta\int\frac{d^3k}{(2\pi)^3}\sum_{\lambda=\pm 1}\mathcal{C}_V(\eta,{\bf k})\times \\
&\quad \quad \quad \times \Bigg\{\left|F_{\bf k}^{(\lambda)}{}'(\eta)\right|^2-\Omega^2_F(\eta,{\bf k})\left|F_{\bf k}^{(\lambda)}(\eta)\right|^2\Bigg\}
\label{eq_vector_action_Fourier},
\end{align}
\end{subequations}
respectively, with
\begin{subequations}
\begin{align}
&\mathcal{C}_S(\eta,{\bf k})=\frac{3k^4m^2(a^2m^2-2\mathcal{H}^2)}{4k^4+3(4k^2+3a^2m^2)(a^2m^2-2\mathcal{H}^2)},
\label{eq_scalar_coeff_Fourier}\\
&\mathcal{C}_V(\eta,{\bf k})=\frac{k^2m^2}{k^2+a^2m^2}
\label{eq_vector_coeff_Fourier}.
\end{align}
\end{subequations}
Only one scalar mode and two vector modes propagate, as expected. For canonical quantization, we introduce the corresponding canonical variables in each sector, namely,
\begin{subequations}
\begin{align}
&s_{\bf k}(\eta)\equiv \sqrt{2\mathcal{C}_S(\eta,{\bf k})}E_{\bf k}(\eta)\qquad && (\text{scalar sector}),
\label{eq_canonical_scalar_variable}\\
&v^{(\lambda)}_{\bf k}(\eta)\equiv \sqrt{2\mathcal{C}_V(\eta,{\bf k})}F_{\bf k}^{(\lambda)}(\eta)\qquad && (\text{vector sector}).
\label{eq_canonical_vector_variable}
\end{align}
\end{subequations}
Consequently, we have
\begin{subequations}
\begin{align}
&\hat{s}(\eta,{\bf x})=\int\frac{d^3k}{(2\pi)^{\frac32}}\left[\mathcal{N}_{\bf k}^{(S)}s_{\bf k}(\eta)\hat{a}_0({\bf k})e^{i{\bf k}\cdot{\bf x}}+\text{h.c.}\right],
\label{eq_canonically_quantized_scalar_variable}\\
&\hat{v}(\eta,{\bf x})=\sum_{\lambda=\pm 1}\int\frac{d^3k}{(2\pi)^{\frac32}}\left[\mathcal{N}_{\bf k}^{(V)}v_{\bf k}^{(\lambda)}(\eta)\hat{a}_\lambda({\bf k})e^{i{\bf k}\cdot{\bf x}}+\text{h.c.}\right],
\end{align}
\end{subequations}
where the ladder operators satisfy $\left[\hat{a}_\lambda({\bf k}),\hat{a}^\dagger_{\lambda'}({\bf p})\right]=\delta_{\lambda\lambda'}\delta^{(3)}({\bf k}-{\bf p})$, and $\mathcal{N}_{\bf k}^{(S)}$ and $\mathcal{N}_{\bf k}^{(V)}$ are normalization constants. Canonical quantization fixes these constants through the following Wronskian conditions:
\begin{subequations}
\begin{align}
&\left|\mathcal{N}_{\bf k}^{(S)}\right|^2\left(s_{\bf k}s_{\bf k}'^*-s_{\bf k}^*s_{\bf k}'\right)=i,
\label{eq_canonical_scalar_wronskian_normalized}\\
&\left|\mathcal{N}_{\bf k}^{(V)}\right|^2\left(v_{\bf k}^{(\lambda)}v_{\bf k}^{(\lambda)}{}'^*-v_{\bf k}^{(\lambda)}{}^*v_{\bf k}^{(\lambda)}{}'\right)=i.
\label{eq_canonical_vector_wronskian_normalized}
\end{align}
\end{subequations}
These conditions ensure the canonical commutation relations between the fields and their respective conjugate momenta, provided that the ladder operators satisfy the canonical commutation relations.

By substituting in Eqs.~\eqref{eq_canonical_scalar_wronskian_normalized} and \eqref{eq_canonical_vector_wronskian_normalized} the expressions of $s_{\bf k}$ and $v_{\bf k}^{(\lambda)}$ in terms of $E_{\bf k}$ and $F_{\bf k}^{(\lambda)}$, we obtain
\begin{subequations}
\begin{align}
&2\mathcal{C}_S(\eta,{\bf k})\left|\mathcal{N}_{\bf k}^{(S)}\right|^2\left(E_{\bf k}E_{\bf k}^*{}'-E_{\bf k}^*E_{\bf k}'\right)=i,
\label{eq_scalar_wronskian}\\
&2\mathcal{C}_V(\eta,{\bf k})\left|\mathcal{N}_{\bf k}^{(V)}\right|^2\left(F_{\bf k}^{(\lambda)}F_{\bf k}^{(\lambda)}{}^*{}'-F_{\bf k}^{(\lambda)}{}^*F_{\bf k}^{(\lambda)}{}'\right)=i.
\label{eq_vector_wronskian}
\end{align}
\end{subequations}
Substituting the mode solutions in Eqs.~\eqref{eq_E-sol-massive} and \eqref{eq_F-sol-massive} for $E_{\bf k}$ and $F_{\bf k}^{(\lambda)}$, respectively, into these conditions, we obtain
\begin{subequations}
\begin{align}
&\left|\mathcal{N}_{\bf k}^{(S)}\right|^2=\frac{2k^4}{3m^2(m^2-2H_I^2)},
\label{eq_norm_constant_scalar}\\
&\left|\mathcal{N}_{\bf k}^{(V)}\right|^2=\frac{k^2}{2m^2}.
\label{eq_norm_constant_vector}
\end{align}
\end{subequations}
All the other scalar and vector modes, namely $A_{\bf k}$, $B_{\bf k}$, $\psi_{\bf k}$ and $V_{\bf k}^{(\lambda)}$, respectively, do not have a kinetic term in the action, and can therefore be eliminated using the corresponding constraint equations. In particular, one can show that each of these modes can be expressed as a linear combination of the propagating field mode in the respective sector (either scalar or vector) and its time derivative\footnote{See Appendix \ref{app_canonical_quantization} for the full calculations.}. By normalizing $E_{\bf k}$ and $F_{\bf k}^{(\lambda)}$ using the corresponding constants, we fix the normalization of all modes in each sector. Accordingly, all the scalar modes are normalized by $\mathcal{N}_{\bf k}^{(S)}$, and all the vector modes by $\mathcal{N}_{\bf k}^{(V)}$.

This normalization is physically meaningful if and only if $m^2>2H_I^2$, in agreement with the Higuchi bound. This ensures $\mathcal{C}_S(\eta,{\bf k})>0$, preventing the emergence of ghost modes in the scalar sector. Outside this mass region, the canonical quantization would not yield physically meaningful observables, since the correct scalar degrees of freedom could not be accounted for. Hence, we restrict our analysis to this mass range.

We note that the normalization constants are singular both at $m^2=0$ and $m^2=2H_I^2$.
\begin{itemize}
\item[-] The former singularity is expected, because there is a finite gap between $m^2=0$ and the mass region allowed by the Higuchi bound. Therefore, the limit $m\to 0$ cannot be taken within the mass range allowed by the Higuchi bound.
\item[-] By contrast, the limit $m^2\to 2H_I^2$ 
can be approached, since the Higuchi bound allows values of $m^2$ arbitrarily close to $2H_I^2$. In this limit, the scalar normalization constant diverges, and the theory may appear inconsistent. However, in the limit $m^2\to 2H_I^2$, the scalar kinetic coefficient $\mathcal{C}_S(\eta,{\bf k})$ vanishes. Therefore, the free Pauli-Fierz theory acquires a further symmetry, called partially massless symmetry. Specifically, the free theory is invariant under the infinitesimal field variation
\begin{equation}
\delta h_{\mu\nu}=(\nabla_\mu\nabla_\nu +H_I^2g_{\mu\nu})\xi(x),
\label{eq_partially_massless_symmetry}
\end{equation}
with $\xi(x)$ a scalar function. This symmetry eliminates the unique scalar mode that propagates when $m^2>2H_I^2$, reducing the number of physical degrees of freedom to $4$. Thus, although formally $\mathcal{N}_{\bf k}^{(S)}\to \infty$, the singularity does not by itself imply a physical divergence, but signals that the scalar canonical variable no longer describes an independent physical degree of freedom at the partially massless point.

However, the partially massless symmetry is, in general, a symmetry of the free theory only. Indeed, the interaction term, proportional to $h_{\mu\nu}T^{\mu\nu}$, is invariant under this field transformation if and only if
\begin{equation}
\nabla_\mu\nabla_\nu T^{\mu\nu}+H_I^2T=0,
\label{eq_partially_massless_symmetry_en-mom}
\end{equation}
with $T\equiv g_{\mu\nu}T^{\mu\nu}$. On shell, with $\nabla_\mu T^{\mu\nu}=0$, this condition is equivalent to requiring $T=0$, that is, a traceless energy-momentum tensor. In particular, the energy-momentum tensor of a massless minimally coupled scalar field, such as the one considered here, is not generally traceless on shell. Therefore, the partially massless theory cannot be recovered at $m^2=2H_I^2$ with the interaction considered here. Nevertheless, the limit $m^2\to 2H_I^2$ of the amplitudes computed in the massive theory can still be investigated, although it cannot automatically be interpreted as an amplitude in a consistent partially massless theory.

By contrast, conformally coupled massless scalar fields, as well as massless vector fields, would satisfy $T=0$ on shell, in four spacetime dimensions and at the classical level. These scenarios provide suitable matter couplings for preserving the partially massless symmetry at the level of the linear interaction. Alternatively, one may adopt a different interaction term that preserves the partially massless symmetry.
\end{itemize}
From now on, all scalar and vector mode functions are understood to include the corresponding normalization factors $\mathcal N_k^{(S)}$ and $\mathcal N_k^{(V)}$, respectively, as determined by canonical quantization. In addition, to avoid the singular partially massless limit, we restrict our analysis to graviton masses well above the Higuchi bound.

\subsection{First order interaction with matter fields in curved spacetime}

Eq.~\eqref{eq_full-lagr-flat} must also be generalized to curved spacetime. For the scalar field and its interaction with the tensor field, we obtain
\begin{subequations}
\begin{align}
&\mathcal{L}_{\phi}^{(\text{flat})}\to \mathcal{L}_{\phi}^{(\text{dS})}=\sqrt{-g}\left[\frac{1}{2}\nabla^{\mu}\phi\nabla_{\mu}\phi-\frac{1}{2}m^2_{\phi}\phi^2\right],
\label{eq_phi-lagr-curved}\\
&\mathcal{L}_{\text{int}}^{(\text{flat})}\to \mathcal{L}_{\text{int}}^{(\text{dS})}=\sqrt{-g}\left[-\frac{1}{\overline{M}_{\text{Pl}}}T_{\mu\nu}^{(0)}h^{\mu\nu}\right],
\label{eq_INT-lagr-curved}
\end{align}
\end{subequations}
with $T_{\mu\nu}^{(0)}$ computed with respect to the background metric $g_{\mu\nu}=a^2\eta_{\mu\nu}$. Finally, we obtain
\begin{equation}
\mathcal{L}_{(\text{curved})}=\mathcal{L}_{\text{PF}}^{(\text{curved})}+\mathcal{L}_{\phi}^{(\text{curved})}+\mathcal{L}_{\text{int}}^{(\text{curved})}.
\label{eq_full-lagr-curved}
\end{equation}
Upon quantization, the scalar field reads
\begin{equation}
\hat{\phi}(\eta,{\bf x})=\int\frac{d^3k}{(2\pi)^{\frac{3}{2}}}\left[\hat{b}({\bf k})\phi_{\bf k}(\eta)e^{i{\bf k}\cdot{\bf x}}+\text{h.c.}\right],
\label{eq_quantum-scalar-field}
\end{equation}
with $\left[\hat{b}({\bf k}),\hat{b}^{\dag}({\bf p})\right]=\delta^{(3)}\left({\bf k}-{\bf p}\right)$. The scalar field modes $\phi_{\bf k}$ satisfy the equation
\begin{equation}
\phi_{\bf k}''+2\mathcal{H}\phi_{\bf k}'+\left(k^2+a^2m^2_{\phi}\right)\phi_{\bf k}=0.
\label{eq_EOM-scalar-field}
\end{equation}
We rewrite Eq.~\eqref{eq_EOM-scalar-field} in terms of $\tilde{\phi}_{\bf k}\equiv a\phi_{\bf k}$, and impose Bunch-Davies initial conditions, obtaining
\begin{equation}
\phi_{\bf k}(\eta)=\frac{1}{a(\eta)}\frac{\sqrt\pi}{2}e^{i\frac{\pi}{2}\left(\nu_{\phi}+\frac{1}{2}\right)}\sqrt{-\eta}H^{(1)}_{\nu_{\phi}}(-k\eta),
\label{eq_scalar-field-sol}
\end{equation}
with $\nu_{\phi}\equiv \sqrt{\frac{9}{4}-\frac{m^2_{\phi}}{H_I^2}}$. For simplicity, we consider massless scalar particles ($\nu_\phi=\frac32$), for which the mode solutions reduce to
\begin{equation}
\phi_{\bf k}(\eta)=\frac{H_I}{\sqrt{2k^3}}(i-k\eta)e^{-ik\eta}.
\label{eq_phi-sol-massless}
\end{equation}

\section{Scalar particle production from massive gravitons in a conformally flat spacetime during inflation}{\label{curved-production}}

For a nonzero graviton mass, both the transversality and tracelessness conditions emerge from the Lagrangian density in Eq.~\eqref{eq_PF-lagr-curved} if and only if the background is an Einstein spacetime \cite{Kolb:2023dzp}. Accordingly, the Pauli-Fierz theory can be generalized only to such geometries. The transversality and tracelessness conditions eliminate five independent components of the symmetric tensor, leaving the five physical degrees of freedom corresponding to the five helicity states.

In Einstein spacetime, the divergence of the equations of motion gives
\begin{equation}
\nabla^{\mu}h_{\mu\nu}-\nabla_{\nu}h=0\implies \nabla^{\mu}\nabla^{\nu}h_{\mu\nu}=\Box h,
\label{eq_div-EOM}
\end{equation}
and substituting this result into the trace of the equations of motion, we obtain
\begin{equation}
\left(m^2-2H_I^2\right)h=0.
\label{eq_trace-EOM}
\end{equation}
These results do not arise directly from the equations of motion reported in Eq.~\eqref{eq_EOM-h-curved}. The latter is obtained after imposing the transversality and tracelessness conditions. To derive Eqs.~\eqref{eq_div-EOM} and \eqref{eq_trace-EOM}, we should start from the Lagrangian in Eq.~\eqref{eq_PF-lagr-curved}, derive the equations of motion and then compute their divergence and trace.

Eq.~\eqref{eq_trace-EOM} shows that, unless $m^2=2H_I^2$, we recover the tracelessness condition $h=0$, whereas Eq.~\eqref{eq_div-EOM} then yields $\nabla^{\mu}h_{\mu\nu}=0$, i.e., the transversality condition. In this context, the Higuchi bound\footnote{For a more detailed discussion, see Appendix \ref{app_Higuchi}.} \cite{Higuchi:1986py, Deser:2001pe, deRham:2012kf, Fasiello:2012rw, Luben:2020wim} constrains the graviton mass to satisfy $m^2> 2H_I^2$, guaranteeing the transversality and tracelessness conditions.

For $\nu$ to be real, we require $\frac{m^2}{H_I^2}<\frac{9}{4}$. Accordingly, we first consider $2<\frac{m^2}{H_I^2}<\frac{9}{4}$, and we refer to this regime as the "massive regime". However, in principle, the Higuchi bound also allows $m^2>\frac94H_I^2$, a mass region that we investigate below. We refer to this case as the "super-massive regime" and discuss it in Sec. \ref{subsupermassive}. The mode solutions reported in Sec.~\ref{SVT} are valid both in the massive and super-massive regimes, with the difference that in the first case $\nu$ is real, while in the second case it is purely imaginary.

\subsection{Tensor field quantization}

In principle, the quantization of the tensor field proceeds from the canonical variables, as discussed in Sec.~\ref{subcanonical-normalization}. The remaining modes can then be expressed in terms of the canonical variables. However, to compute the production amplitude associated with $h\to\phi\phi$, we can formally quantize each component of $h_{\mu\nu}$. In this representation, a massive tensor field $h_{\mu\nu}$ has nonzero scalar, vector and tensor modes, corresponding to five distinct helicity states. Each of them is created or annihilated by the corresponding creation or annihilation operator, namely $\hat{a}_{\lambda}^{\dag}$ and $\hat{a}_{\lambda}$, respectively. In particular, $\lambda=0$ labels the scalar mode, $\lambda=\pm 1$ are associated with the vector particle states, and $\lambda=\pm 2$ with the tensor ones. Thus, we can formally write
\begin{subequations}
\begin{align}
&\hat{h}_{00}(\eta,{\bf x})=\int\frac{d^3k}{(2\pi)^{\frac{3}{2}}}\left[\hat{a}_0({\bf k})A_{\bf k}(\eta)e^{i{\bf k}\cdot{\bf x}}+\text{h.c.}\right],
\label{eq_scalarmode-QUANTIZATION}\\
&\hat{h}_{0i}(\eta,{\bf x})=\int\frac{d^3k}{(2\pi)^{\frac{3}{2}}}\Bigg[\Bigg(\hat{a}_0({\bf k})ik_iB_{\bf k}(\eta)+\notag\\&\quad \quad \quad \quad +\sum_{\lambda=\pm 1}\hat{a}_{\lambda}({\bf k})\epsilon_i^{(\lambda)}({\bf k})V_{\bf k}(\eta)\Bigg)e^{i{\bf k}\cdot{\bf x}}+\text{h.c.}\Bigg],
\label{eq_vectormode-QUANTIZATION}\\
&\hat{h}_{ij}(\eta,{\bf x})=\int\frac{d^3k}{(2\pi)^{\frac{3}{2}}}\Bigg{\{}\Bigg{[}\hat{a}_0({\bf k})\left(\delta_{ij}\psi_{\bf k}(\eta)-k_ik_jE_{\bf k}(\eta)\right)+\notag\\&\quad \quad \quad \quad +\sum_{\lambda=\pm 1}\hat{a}_{\lambda}({\bf k})\left(ik_i\epsilon_j^{(\lambda)}({\bf k})+ik_j\epsilon_i^{(\lambda)}({\bf k})\right)F_{\bf k}^{(\lambda)}(\eta)+\notag\\&\quad \quad \quad \quad +\sum_{\lambda=\pm 2}\hat{a}_{\lambda}({\bf k})\epsilon_{ij}^{(\lambda)}({\bf k})h_{\bf k}^{(\lambda)}(\eta)\Bigg{]}e^{i{\bf k}\cdot{\bf x}}+\text{h.c.}\Bigg{\}},
\label{eq_tensormode-QUANTIZATION}
\end{align}
\end{subequations}
with $\left[\hat{a}_{\lambda}({\bf k}),\hat{a}^\dag_{\lambda'}({\bf p})\right]=\delta_{\lambda\lambda'}\delta^{(3)}\left({\bf k}-{\bf p}\right)$. The transverse polarization vectors $\epsilon_i^{(\lambda)}({\bf k})$ satisfy Eqs.~\eqref{eq_propr-transv-pol-vect}-\eqref{eq_propr-compl-pol-vect}, while the transverse-traceless polarization tensors $\epsilon_{ij}^{(\lambda)}({\bf k})$ satisfy Eqs.~\eqref{eq_propr-transv-pol-tens}-\eqref{eq_propr-compl-pol-tens}.

We remark that this mode expansion provides a representation for the subsequent calculations without constituting an independent canonical quantization procedure. For the canonical quantization of scalar and vector modes, we refer to Sec.~\ref{subcanonical-normalization}, while for the tensor sector we refer to Appendix \ref{app_canonical_quantization}.

\subsection{Calculation of the transition amplitude}

In semiclassical treatments, gravitational particle production is generally described in terms of nonzero Bogoliubov coefficients, which provide the dominant contributions to the particle number. In this picture, the interaction between the classical metric perturbations and matter contributes to the overall particle number as a second order correction. This correction describes particle production from the vacuum in the presence of a classical metric perturbation acting as an external source. The corresponding process can be summarized as $\Psi\ket{0}\to \ket{\phi\phi}$. In our approach, we quantize the gravitational perturbations, and it is natural to consider the process $\ket{h}\to\ket{\phi\phi}$ as the main mechanism of particle production. In this case, the initial state contains a graviton. 

Consequently, this framework does not describe particle production from the vacuum in the strict sense. Accordingly, we may interpret the mechanism investigated in this work as an extension of the semiclassical description of the Parker effect, providing \emph{de facto} a second order quantum correction. In this respect, we generalize the case of massless gravitons \cite{Dubbini:2026kzg} to massive spin-2 particles.

First, we compute the transition amplitude for the process $h\to \phi\phi$. For notational convenience, we write this amplitude as
\begin{equation}
\braket{\phi({\bf q_1})\phi({\bf q_2})|\hat{\mathcal{S}}|h({\bf p},\lambda)}=\frac{1}{\overline{M}_{\text{Pl}}}\left[\mathcal{A}_{00}+2\mathcal{A}_{0i}+\mathcal{A}_{ij}\right],
\label{eq_amplitude-massive}
\end{equation}
with
\begin{subequations}
\begin{align}
&\mathcal{A}^{(\lambda)}_{00}\equiv\int d^4x\braket{0|\hat{b}({\bf q_1})\hat{b}({\bf q_2})\hat{T}^{(0)}_{00}\hat{h}_{00}\hat{a}^\dagger_\lambda({\bf p})|0},
\label{eq_A00-def}\\
&\mathcal{A}^{(\lambda)}_{0i}\equiv -\int d^4x\braket{0|\hat{b}({\bf q_1})\hat{b}({\bf q_2})\hat{T}^{(0)}_{0i}\hat{h}_{0i}\hat{a}^\dagger_\lambda({\bf p})|0},
\label{eq_A0i-def}\\
&\mathcal{A}^{(\lambda)}_{ij}\equiv \int d^4x\braket{0|\hat{b}({\bf q_1})\hat{b}({\bf q_2})\hat{T}_{ij}^{(0)}\hat{h}_{ij}\hat{a}^\dagger_{\lambda}({\bf p})|0}.
\label{eq_Aij-def}
\end{align}
\end{subequations}
In the expressions above, the energy-momentum tensor is computed from the quantum scalar field in Eq.~\eqref{eq_quantum-scalar-field}, while the quantum tensor field components are given by Eqs.~\eqref{eq_scalarmode-QUANTIZATION}-\eqref{eq_tensormode-QUANTIZATION}. 

Thus, we obtain
\begin{subequations}
\begin{align}
&\mathcal{A}^{(\lambda)}_{00}=\delta_{0\lambda}\frac{\delta^{(3)}(\mathbf{p}-\mathbf{q}_1-\mathbf{q}_2)}{(2\pi)^{3/2}}
\mathcal I_{00}({\bf q_1},{\bf q_2},{\bf p}),
\label{eq_A00}\\
&\mathcal{A}^{(\lambda)}_{0i}=\mathcal{A}^{(\lambda)}_{0i,S}+\mathcal{A}^{(\lambda)}_{0i,V},
\label{eq_A0i}\\
&\mathcal{A}^{(\lambda)}_{ij}=\mathcal{A}^{(\lambda)}_{ij,S}+\mathcal{A}^{(\lambda)}_{ij,V}+\mathcal{A}^{(\lambda)}_{ij,T},
\label{eq_Aij}
\end{align}
\end{subequations}
with
\begin{subequations}
\begin{align}
&\mathcal{A}^{(\lambda)}_{0i,S}\equiv -\delta_{0\lambda}\frac{\delta^{(3)}({\bf{p}}-{\bf{q_1}}-{\bf{q_2}})}{(2\pi)^{3/2}}\mathcal{I}_{0i}^{(S)}({\bf q_1},{\bf q_2},{\bf p}),
\label{eq_A0i-S}\\
&\mathcal{A}^{(\lambda)}_{0i,V}\equiv i\left(\delta_{1\lambda}+\delta_{-1\lambda}\right)\frac{\delta^{(3)}({\bf{p}}-{\bf{q_1}}-{\bf{q_2}})}{(2\pi)^{3/2}}\times \notag \\& \quad \quad \quad \quad \times \left({\bf{\epsilon}^{(\lambda)}}({\bf p})\cdot{\bf{q_2}}\right)\mathcal{I}_{0i}^{(V)}({\bf q_1},{\bf q_2},{\bf p}),
\label{eq_A0i-V}\\
&\mathcal{A}^{(\lambda)}_{ij,S}\equiv \delta_{0\lambda}
\frac{\delta^{(3)}(\mathbf{p}-\mathbf{q}_1-\mathbf{q}_2)}
{(2\pi)^{3/2}}\mathcal{I}_{ij}^{(S)}({\bf q_1},{\bf q_2},{\bf p}),
\label{eq_Aij-S}\\
&\mathcal{A}^{(\lambda)}_{ij,V}\equiv -i\left(\delta_{1\lambda}+\delta_{-1\lambda}\right)
\frac{2\delta^{(3)}(\mathbf{p}-\mathbf{q}_1-\mathbf{q}_2)}
{(2\pi)^{3/2}}
\times \notag \\& \quad \quad \quad \quad \times \left({\bf \epsilon^{(\lambda)}(\mathbf{p})}\cdot {\bf q_2}\right)\left(q_1^2-q_2^2\right)\mathcal{I}_{ij}^{(V)}({\bf q_1},{\bf q_2},{\bf p}),
\label{eq_Aij-V}\\
&\mathcal{A}^{(\lambda)}_{ij,T}\equiv -\left(\delta_{2\lambda}+\delta_{-2\lambda}\right)\frac{2\delta^{(3)}(\mathbf{p}-\mathbf{q}_1-\mathbf{q}_2)}
{(2\pi)^{3/2}}
\times \notag\\&\quad \quad \quad \quad \times (q_1)_i(q_2)_j\epsilon^{(\lambda)}_{ij}(\mathbf{p})\mathcal{I}_{ij}^{(T)}({\bf q_1},{\bf q_2},{\bf p}).
\label{eq_Aij-T}
\end{align}
\end{subequations}
In the equations above, the functions $\mathcal{I}$ of the momenta are defined as follows\footnote{We specify the time integration interval below.}:
\begin{subequations}
\begin{align}
&\mathcal{I}_{00}({\bf q_1},{\bf q_2},{\bf p})\!\equiv \!\!\!\int \!\!d\eta A_{\bf p}\left[\phi_{\bf q_1}^{*\prime}\!\phi_{\bf q_2}^{*\prime}\!\!+\!\left(a^2m_\phi^2\!-\!\mathbf{q_1}\!\!\cdot\!\mathbf{q_2}\right)\!\phi_{\bf q_1}^*\phi_{\bf q_2}^*\right],
\label{eq_I00-def}\\
&\mathcal{I}_{0i}^{(S)}({\bf q_1},{\bf q_2},{\bf p})\!\equiv \!\!\!\int \!\!d\eta B_{\bf p}\!\left[(\mathbf{p}\!\cdot\!\mathbf{q_2})\phi_{\bf q_1}^{\ast\prime}\phi_{\bf q_2}^\ast\!+\!(\mathbf{p}\!\cdot\!\mathbf{\bf q_1})\phi_{\bf q_2}^{\ast\prime}\phi_{\bf q_1}^\ast \right],
\label{eq_I0i-S-def}\\
&\mathcal{I}_{0i}^{(V)}({\bf q_1},{\bf q_2},{\bf p})\equiv \int \!\!d\eta V_{\bf p}^{(\lambda)}\left[ \phi_{\bf q_1}^{\ast\prime}\phi_{\bf q_2}^\ast - \phi_{\bf q_2}^{\ast\prime}\phi_{\bf q_1}^\ast \right],
\label{eq_I0i-V-def}\\
&\mathcal{I}_{ij}^{(S)}({\bf q_1},{\bf q_2},{\bf p})\equiv \int \!\!d\eta\left(\delta_{ij}\psi_{\bf p}-p_i p_j E_{\bf p}\right)\times \notag \\& \times \!\!\Big\{\!\delta_{ij}\phi^{*\prime}_{\bf q_1}\phi^{*\prime}_{\bf q_2}\!\!-\!\!\Big[2(q_1)_i(q_2)_j\!-\!\delta_{ij}\mathbf{q_1}\!\!\cdot\!\mathbf{q_2}\!+\!\delta_{ij}a^2m_\phi^2\Big]\phi^*_{\bf q_1}\phi^*_{\bf q_2}\Big\},
\label{eq_Iij-S-def}\\
&\mathcal{I}_{ij}^{(V)}({\bf q_1},{\bf q_2},{\bf p})\equiv \int \!\!d\eta F^{(\lambda)}_{\bf p}\phi^*_{\bf q_1}\phi^*_{\bf q_2},
\label{eq_Iij-V-def}\\
&\mathcal{I}_{ij}^{(T)}({\bf q_1},{\bf q_2},{\bf p})\equiv \int \!\!d\eta h^{(\lambda)}_{\bf p}\phi^*_{\bf q_1}\phi^*_{\bf q_2}.
\label{eq_Iij-T-def}
\end{align}
\end{subequations}
Taking the squared modulus of Eq.~\eqref{eq_amplitude-massive} and summing over $\lambda$, we obtain\footnote{For the full calculation, see Appendix \ref{app_amplitude-massive-calculation}.}
\begin{equation}
\begin{split}
&\sum_{\lambda}\left|\braket{\phi({\bf q_1})\phi({\bf q_2})|\hat{\mathcal{S}}|h({\bf p},\lambda)}\right|^2\!\!=\!\frac{\delta^{(3)}\!\left({\bf p}-{\bf q_1}-{\bf q_2}\right)}{\overline{M}^2_{\text{Pl}}}\frac{V}{(2\pi)^6}\times \\&\times \Bigg{[}\left|\mathcal{I}_{00}-2\mathcal{I}_{0i}^{(S)}+\mathcal{I}_{ij}^{(S)}\right|^2+\frac{4q_1^2q_2^2(1-x^2)}{p^2}\times\\&\times \left|\left(q_1^2-q_2^2\right)\mathcal{I}_{ij}^{(V)}-\mathcal{I}_{0i}^{(V)}\right|^2+\frac{2q_1^4q_2^4(1-x^2)^2}{p^4}\left|\mathcal{I}_{ij}^{(T)}\right|^2\Bigg{]}.
\end{split}
\label{eq_amplitude-summed-massive}
\end{equation}
To simplify the notation, we define
\begin{subequations}
\begin{align}
&\mathcal{I}_S\equiv \mathcal{I}_{00}-2\mathcal{I}_{0i}^{(S)}+\mathcal{I}_{ij}^{(S)},
\label{eq_IS-def}\\
&\mathcal{I}_V\equiv (q_1^2-q_2^2)\mathcal{I}_{ij}^{(V)}-\mathcal{I}_{0i}^{(V)},
\label{eq_IV-def}\\
&\mathcal{I}_T\equiv \mathcal{I}_{ij}^{(T)}.
\label{eq_IT-def}
\end{align}
\end{subequations}
The number of particles produced in the process $h\to \phi\phi$ can be obtained from the corresponding production amplitude. In particular, we start from the corresponding transition coefficient in a finite volume
\begin{equation}
 C_{{\bf q}_1{\bf q}_2}^{(\lambda)}
 \equiv
 {}_V\langle
 0_h;\phi({\bf q}_1)\phi({\bf q}_2)
 |\hat S|
 h({\bf p},\lambda);0_\phi
 \rangle_V,
\label{eq_C-definition-production}
\end{equation}
which is related to Eq.~\eqref{eq_amplitude-massive} through the following prescription:
\begin{equation}
 \delta^{(3)}({\bf k}-{\bf k}')
 \longrightarrow
 \frac{V}{(2\pi)^3}\delta_{{\bf k},{\bf k}'},
 \qquad
 |{\bf k}\rangle=
 \sqrt{\frac{V}{(2\pi)^3}}\,
 |{\bf k}\rangle_V .
\label{eq_box-normalization-production}
\end{equation}
By taking the squared modulus and summing over the polarizations, we obtain
\begin{equation}
\begin{split}
 \sum_{\lambda}
 \left|C_{{\bf q}_1{\bf q}_2}^{(\lambda)}\right|^2
 =&
 \frac{\delta_{{\bf p},{\bf q}_1+{\bf q}_2}}{\overline{M}_{\text{Pl}}^2V}
 \Bigg[\left|\mathcal{I}_S\right|^2+\frac{4q_1^2q_2^2(1-x^2)}{p^2}\left|\mathcal{I}_V\right|^2+\\
 &+\frac{2q_1^4q_2^4(1-x^2)^2}{p^4}\left|\mathcal{I}_T\right|^2\Bigg],
\end{split}
\label{eq_C-squared-production}
\end{equation}
where we employed Eq.~\eqref{eq_amplitude-summed-massive}. For a fixed incoming graviton mode $({\bf p,\lambda})$, the initial state reads
\begin{equation}
 |\Psi\rangle=
 |h({\bf p},\lambda)\rangle
 |0\rangle_\phi |0\rangle_\phi.
\label{eq_initial-state-production}
\end{equation}
Its first order evolution can be written as
\begin{equation}
\begin{split}
 |\Psi_{{\bf p},\lambda}\rangle
 =&
 \frac{1}
 {\sqrt{1+{\cal P}_{\bf p}^{(\lambda)}}}
 \Bigg[
 |h({\bf p},\lambda)\rangle
 |0\rangle_\phi |0\rangle_\phi
 \\
 &+
 \sum_{{\bf q_1},{\bf q_2}}
 C_{{\bf q}_1{\bf q}_2}^{(\lambda)}
 |0\rangle_h
 |\phi({\bf q}_1)\rangle
 |\phi({\bf q}_2)\rangle
 \Bigg],
\end{split}
\label{eq_total-state-production}
\end{equation}
where ${\cal P}_{\bf p}^{(\lambda)}$ is given by
\begin{equation}
 {\cal P}_{\bf p}^{(\lambda)}
 \equiv
 \sum_{{\bf q_1},{\bf q_2}}
 \left|C_{{\bf q}_1{\bf q}_2}^{(\lambda)}\right|^2,
\label{eq_pair-probability-production}
\end{equation}
yielding the total pair production probability per incoming graviton mode and polarization ${\cal P}_{\bf p}^{(\lambda)}/(1+{\cal P}_{\bf p}^{(\lambda)})$.

The comoving number density of produced particles is thus
\begin{equation}
na^3=\frac{1}{V}\sum_{\lambda}\sum_{{\bf p}}\frac{\mathcal{P}_{\bf p}^{(\lambda)}}{1+\mathcal{P}_{\bf p}^{(\lambda)}}.
\label{eq_n-discrete}
\end{equation}

\subsection{Characterization of the particle production process in terms of the initial and final states}

For the process $h\to\phi\phi$ to remain perturbative, we require $\mathcal{P}_{\bf p}^{(\lambda)}\ll 1$, or equivalently $\mathcal{P}_{\bf p}\equiv \sum_\lambda \mathcal{P}_{\bf p}^{(\lambda)}\ll 1$. In the continuum limit, this is
\begin{equation}
\begin{split}
\mathcal{P}_{\bf p}=&\frac{1}{\overline{M}_\text{Pl}^2}\int\frac{d^3q_1}{(2\pi)^3}\Bigg[\left|\mathcal{I}_S\right|^2+\frac{4q_1^2q_2^2(1-x^2)}{p^2}\left|\mathcal{I}_V\right|^2+\\
 &+\frac{2q_1^4q_2^4(1-x^2)^2}{p^4}\left|\mathcal{I}_T\right|^2\Bigg],
\end{split}
\label{eq_Pp-continuum}
\end{equation}
where we replace the discrete sums by integrals according to $\sum_{\bf k}\to \frac{V}{(2\pi)^3}\int d^3k$. In addition, $q_2=|{\bf p}-{\bf q_1}|$ and $x=\frac{{\bf q_1}\cdot{\bf q_2}}{q_1q_2}=\frac{{\bf q_1}\cdot({\bf p}-{\bf q_1})}{q_1|{\bf p}-{\bf q_1}|}=\frac{p^2-q_1^2-q_2^2}{2q_1q_2}$.

\begin{figure}
\includegraphics[width=0.48\textwidth]{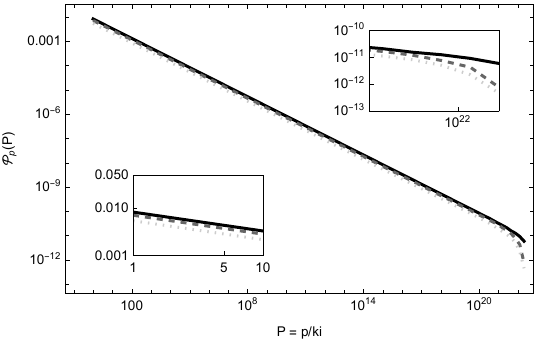}
\caption{On a log-log scale, we plot $\mathcal{P}_{\bf p}$ with respect to the rescaled graviton momentum $P\equiv \frac{p}{k_\text{i}}$. We select $\nu=\frac{1}{5}$, within the massive regime. We separately show the scalar (black line), vector (dashed dark gray line) and tensor (dotted light gray line) contributions.}
\label{fig_Pp-SVT}
\end{figure}

For convenience, the integration measure $d^3q_1$ may be rewritten as $2\pi q_1^2dq_1d\xi$, with $\xi=\frac{{\bf p}\cdot{\bf q_1}}{pq_1}=\frac{p^2+q_1^2-q_2^2}{2pq_1}$. Noting that $d\xi=-\frac{q_2}{pq_1}dq_2$, we change the integration variables according to $(q_1,\xi)\to (q_1,q_2)$, with Jacobian determinant $\mathcal{J}=\frac{q_2}{pq_1}$. Finally, we obtain
\begin{equation}
\begin{split}
\mathcal{P}_{\bf p}=&\frac{1}{4\pi^2\overline{M}_\text{Pl}^2}\int_{\mathcal{D}_n} dq_1dq_2\frac{q_1q_2}{p}\Bigg[\left|\mathcal{I}_S\right|^2+\\
 &+\frac{4q_1^2q_2^2(1-x^2)}{p^2}\left|\mathcal{I}_V\right|^2+\frac{2q_1^4q_2^4(1-x^2)^2}{p^4}\left|\mathcal{I}_T\right|^2\Bigg],
\end{split}
\label{eq_Pp-continuum-final}
\end{equation}
with $x=\frac{p^2-q_1^2-q_2^2}{2q_1q_2}$ and
\begin{equation}
\mathcal{D}_n:\begin{cases}
k_i<q_1<0.01k_*\\ \text{max}\left\{k_\text{i},|p-q_1|\right\}<q_2<\text{min}\left\{0.01k_*,p+q_1\right\}
\end{cases}.
\label{eq_De}
\end{equation}
This integration domain guarantees momentum conservation, ${\bf p}={\bf q_1}+{\bf q_2}$, and limits the scalar field modes to super-Hubble scales. In particular, this restriction is based on two main arguments.
\begin{itemize}
\item[-] From a quantum field theory perspective, the restriction to super-Hubble modes introduces a UV cutoff in the momentum-space integrals, allowing us to isolate the long-wavelength contribution to particle production.
\item[-] From a cosmological perspective, we restrict our analysis to super-Hubble modes to characterize the long-wavelength contribution to particle production during inflation. This enhances the predictability of the model with respect to classical observables. This argument may suggest that the super-Hubble restriction should only concern the final particle states. However, momentum conservation also constrains the graviton momentum to be super-Hubble, and accordingly we take $p\in[k_\text{i},0.01k_*]$ as well.
\end{itemize}
Within these bounds, the integration domain $\mathcal{D}_n$ is well defined. Finally, we specify the horizon reference scale $k_\star$. This choice affects the particle production estimate insofar as the larger $k_\star$, the shorter the duration of the process, and the wider the considered super-Hubble momentum region. We select the horizon reference scale $k_*=k_\text{i}e^{N_\star}$, with $N_\star=56$. Accordingly, we consider the production process only during the last $\sim 4$ e-foldings, and simultaneously we select a large super-Hubble momentum domain. Further, this choice guarantees that the function $\mathcal{P}_{\bf p}$ is much smaller than unity, preserving the perturbative nature of the considered process. As a check of the perturbative regime, in Fig.~\ref{fig_Pp-SVT} we show $\mathcal{P}_{\bf p}$ as a function of the rescaled graviton momentum $P\equiv \frac{p}{k_\text{i}}$. We plot separately
\begin{subequations}
\begin{align}
&\mathcal{P}_{\bf p}^{(S)}(p)=\frac{1}{4\pi^2\overline{M}_\text{Pl}^2}\int_{\mathcal{D}_n} dq_1dq_2\frac{q_1q_2}{p}\left|\mathcal{I}_S\right|^2
\label{eq_Pp-scalar},\\
&\mathcal{P}_{\bf p}^{(V)}(p)=\frac{1}{\pi^2\overline{M}_\text{Pl}^2}\int_{\mathcal{D}_n} dq_1dq_2\frac{q_1^3q_2^3(1-x^2)}{p^3}\left|\mathcal{I}_V\right|^2
\label{eq_Pp-vector},\\
&\mathcal{P}_{\bf p}^{(T)}(p)=\frac{1}{2\pi^2\overline{M}_\text{Pl}^2}\int_{\mathcal{D}_n} dq_1dq_2\frac{q_1^5q_2^5(1-x^2)^2}{p^5}\left|\mathcal{I}_T\right|^2
\label{eq_Pp-tensor},
\end{align}
\end{subequations}
representing the scalar, vector and tensor contributions, respectively.

As shown in Fig.~\ref{fig_Pp-SVT}, the transition probability decreases with the graviton momentum, so that particle production is more efficient for gravitons with lower momenta. Moreover, the three curves associated with the scalar, vector and tensor modes appear nearly degenerate. To distinguish their contributions, we magnify the low and high momentum regions. The enlarged regions show that the three curves, although very close, do not coincide.

Using the definition of $\mathcal{P}_{\bf p}$, and assuming $\mathcal{P}_{\bf p}\ll 1$, Eq.~\eqref{eq_n-discrete} reduces to
\begin{equation}
na^3=\frac{1}{2\pi^2}\int_{k_\text{i}}^{0.01k_\star} p^2\mathcal{P}_{\bf p}(p)dp.
\label{eq_n-cont}
\end{equation}
The function $\mathcal{P}_{\bf p}$ characterizes the pair production in terms of the initial particle state, that is, in terms of the incoming graviton momentum. We next characterize the final particle states. To do so, we consider the integrand in Eq.~\eqref{eq_n-cont}, and change variables according to $dp=\frac{q_1q_2}{p}dx$. Accordingly, we describe the final particle state in terms of both the scalar particle momenta and their emission angle. We thus define
\begin{subequations}
\begin{align}
&\mathcal{K}_S(q_1,q_2,x)\equiv\frac{1}{k_\text{i}^3}q_1^2q_2^2\left|\mathcal{I}_S\right|^2
\label{eq_Ks-function},\\
&\mathcal{K}_V(q_1,q_2,x)\equiv\frac{1}{k_\text{i}^3}\frac{4q_1^4q_2^4(1-x^2)}{p^2(q_1,q_2,x)}\left|\mathcal{I}_V\right|^2
\label{eq_Kv-function},\\
&\mathcal{K}_T(q_1,q_2,x)\equiv\frac{1}{k_\text{i}^3}\frac{2q_1^6q_2^6(1-x^2)^2}{p^4(q_1,q_2,x)}\left|\mathcal{I}_T\right|^2
\label{eq_Kt-function},
\end{align}
\end{subequations}
and $\mathcal{K}(q_1,q_2,x)$ their sum, such that
\begin{equation}
na^3=\frac{k_\text{i}^3}{8\pi^2\overline{M}_\text{Pl}^2}\int_{\tilde{\mathcal{D}}_n}dq_1dq_2\int_{x_-(q_1,q_2)}^{x_+(q_1,q_2)} dx\mathcal{K}(q_1,q_2,x),
\label{eq_n-K0}
\end{equation}
with
\begin{subequations}
\begin{align}
&x_-(q_1,q_2)\equiv \text{max}\left\{-1,\frac{k_\text{i}^2-q_1^2-q_2^2}{2q_1q_2}\right\},
\label{eq_xmin}\\
&x_+(q_1,q_2)\equiv\text{min}\left\{1,\frac{(0.01k_*)^2-q_1^2-q_2^2}{2q_1q_2}\right\}
\label{eq_xmax}.
\end{align}
\end{subequations}
The integration bounds $x_-(q_1,q_2)$ and $x_+(q_1,q_2)$ guarantee momentum conservation, in addition to $x\in[-1,1]$. At first sight, the integration domain $\tilde{\mathcal{D}}_n$ appears to be the square $[k_\text{i},0.01k_*]^2$. However, for $\tilde{\mathcal{D}}_n$ to be well defined, we require that $x_-(q_1,q_2)<x_+(q_1,q_2)$ independently of $q_1$ and $q_2$. This condition is satisfied without further restricting the integration domain of $q_1$ and $q_2$, and accordingly
\begin{equation}
\tilde{\mathcal{D}}_n:\begin{cases}
k_\text{i}<q_1<0.01k_*\\ k_\text{i}<q_2<0.01k_*
\end{cases}.
\label{eq_domain_Dtilde}
\end{equation}
The function $\mathcal{K}_0(q_1,q_2,x)$ represents the momentum spectrum of the final scalar particle states. In this formulation, we allow the scalar momenta $q_1$ and $q_2$ to vary freely within the super-Hubble scales, while momentum conservation and the fact that $p\in[k_\text{i},0.01k_*]$ are guaranteed by the integration bounds for $x$ in Eqs.~\eqref{eq_xmin} and \eqref{eq_xmax}. Accordingly, the momentum $p$ is replaced by $p=\sqrt{q_1^2+q_2^2+2q_1q_2x}$ to characterize the produced scalar particles. Computing the comoving number density of particles from either Eq.~\eqref{eq_n-cont} or Eq.~\eqref{eq_n-K0} yields the same result.

\begin{figure*}
\includegraphics[width=1.02\textwidth]{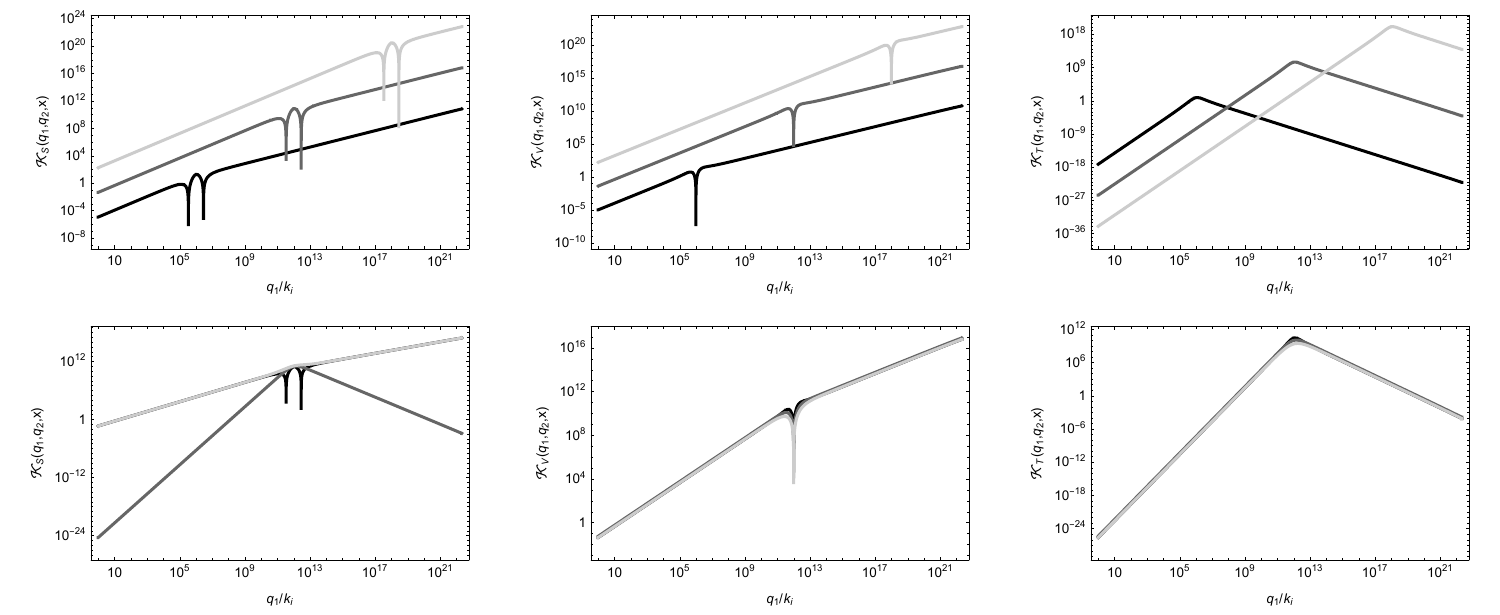}
\caption{All panels are shown on logarithmic axes. The vertical axes are rescaled by a factor of $10^{110}$. We use $\nu=\frac15$ in all the plots. \emph{First row.} The plots show the functions $\mathcal{K}_S(q_1,q_2,x)$, $\mathcal{K}_V(q_1,q_2,x)$ and $\mathcal{K}_T(q_1,q_2,x)$ obtained using super-Hubble modes as a function of $\frac{q_1}{k_\text{i}}$ for selected values of $\frac{q_2}{k_\text{i}}$, with $x=-0.5$. We select $\frac{q_2}{k_\text{i}}=10^6$ (black lines), $\frac{q_2}{k_\text{i}}=10^{12}$ (dark gray lines) and $\frac{q_2}{k_\text{i}}=10^{18}$ (light gray lines). \emph{Second row.} The plots show the functions $\mathcal{K}_S(q_1,q_2,x)$, $\mathcal{K}_V(q_1,q_2,x)$ and $\mathcal{K}_T(q_1,q_2,x)$ as a function of $\frac{q_1}{k_\text{i}}$ obtained using super-Hubble modes for selected values of $x$, with $\frac{q_2}{k_\text{i}}=10^{12}$. We select $x=-0.5$ (black lines), $x=0$ (dark gray lines) and $x=0.5$ (light gray lines).}
\label{fig_K-SH-scales}
\end{figure*}

We note that $\mathcal{K}(q_1,q_2,p)$ is symmetric under the exchange $q_1\leftrightarrow q_2$, as a consequence of both the homogeneity of the spacetime and the indistinguishability of the scalar particles. In Fig.~\ref{fig_K-SH-scales}, we show the behavior of the functions $\mathcal{K}_S(q_1,q_2,x)$, $\mathcal{K}_V(q_1,q_2,x)$ and $\mathcal{K}_T(q_1,q_2,x)$ with respect to both the momenta of the scalar particles and their emission angle.
\begin{itemize}
\item[-] The scalar contribution $\mathcal{K}_S$ generally increases with the momentum $q_1$. Specifically, a local maximum occurs at $q_1=q_2$, possibly reflecting the homogeneity of the spacetime and the symmetry under the exchange of the two scalar particles. Moreover, for $q_1=q_2$, the function $\mathcal{K}_S$ is independent of the relative emission angle, whereas away from this regime particle production in mutually orthogonal directions is strongly suppressed. Conversely, for $q_1\neq q_2$, parallel and antiparallel particle momentum configurations are equally probable.
\item[-] The vector contribution $\mathcal{K}_V$ is on average an increasing function of the momentum $q_1$. It vanishes for $q_1=q_2$, as follows from its analytic expression. The dependence on the angle is negligible, that is, all the emission angles are almost equally probable. In particular, antiparallel configurations are mildly favored with respect to parallel ones.
\item[-] The tensor contribution $\mathcal{K}_T$ has a global maximum at $q_1=q_2$, and decreases away from this point. Moreover, $\mathcal{K}_T$ is weakly dependent on the emission angle, slightly favoring antiparallel configurations.
\end{itemize}

\subsection{Super-massive regime}{\label{subsupermassive}}

So far, we have considered $2H_I^2<m^2<\frac{9}{4}H_I^2$, such that $0<\nu<\frac12$. However, higher values of the mass are theoretically allowed, and we now investigate this mass range. When $m^2>\frac{9}{4}H_I^2$, the order $\nu$ of the Hankel functions appearing in the mode solutions becomes purely imaginary, so that we write $\nu=i \mu$, with $\mu\equiv\sqrt{\frac{m^2}{H_I^2}-\frac{9}{4}}$. The exact mode solutions derived above can be analytically continued to imaginary values of $\nu$, as can the expressions for $\mathcal{P}_{\bf p}(p)$ and $\mathcal{K}(q_1,q_2,x)$. Nonetheless, the physical behavior of the corresponding modes changes qualitatively. In particular, the imaginary Hankel order induces an oscillatory dependence on the logarithm of the super-Hubble variable. We therefore extend the previous analysis to imaginary $\nu$, retaining the corresponding oscillatory structure of the mode functions.

\begin{figure}
\includegraphics[width=0.5\textwidth]{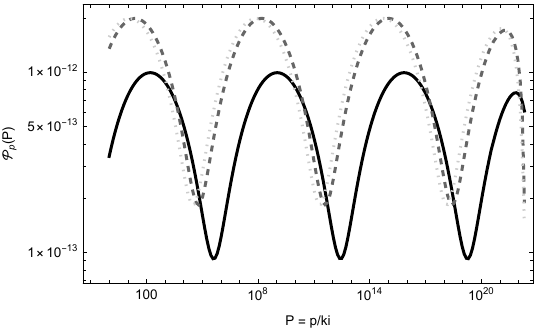}
\caption{On a log-log scale, we plot $\mathcal{P}_{\bf p}$ with respect to the rescaled graviton momentum $P\equiv \frac{p}{k_\text{i}}$. We select $\mu=\frac{1}{5}$, within the super-massive regime. We separately show the scalar (black line), vector (dashed dark gray line) and tensor (dotted light gray line) contributions.}
\label{fig_Pp-SVT-supermassive}
\end{figure}

In Fig.~\ref{fig_Pp-SVT-supermassive}, we plot the transition probability $\mathcal{P}_{\bf p}$ with respect to the rescaled momentum $P\equiv \frac{p}{k_\text{i}}$. The imaginary order of the Hankel functions induces periodic oscillations of constant amplitude in the particle number spectrum. Accordingly, graviton states with low and high momenta yield on average the same number of particles.

\begin{figure*}
\includegraphics[width=1.0\textwidth]{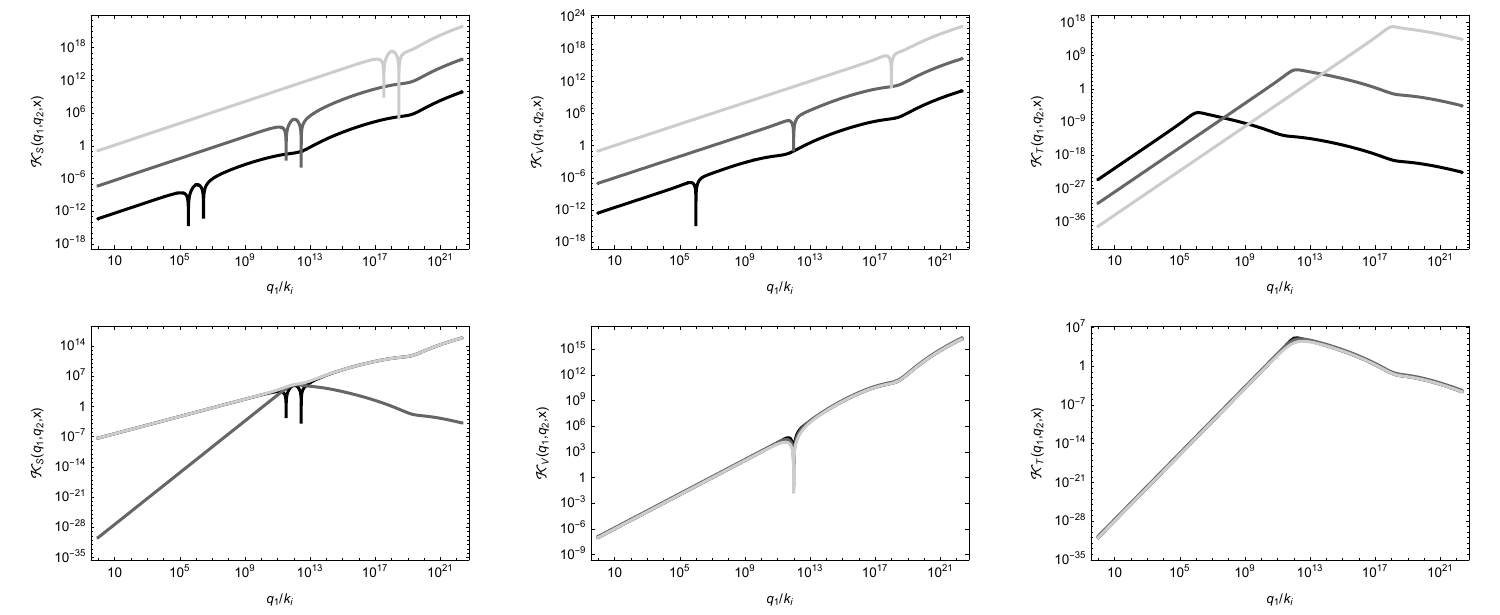}
\caption{All panels are shown on logarithmic axes. The vertical axes are rescaled by a factor of $10^{110}$. We use $\mu=\frac15$ in all the plots. \emph{First row.} The plots show the functions $\mathcal{K}_S(q_1,q_2,x)$, $\mathcal{K}_V(q_1,q_2,x)$ and $\mathcal{K}_T(q_1,q_2,x)$ obtained using super-Hubble modes as a function of $\frac{q_1}{k_\text{i}}$ for selected values of $\frac{q_2}{k_\text{i}}$, with $x=-0.5$. We select $\frac{q_2}{k_\text{i}}=10^6$ (black lines), $\frac{q_2}{k_\text{i}}=10^{12}$ (dark gray lines) and $\frac{q_2}{k_\text{i}}=10^{18}$ (light gray lines). \emph{Second row.} The plots show the functions $\mathcal{K}_S(q_1,q_2,x)$, $\mathcal{K}_V(q_1,q_2,x)$ and $\mathcal{K}_T(q_1,q_2,x)$ as a function of $\frac{q_1}{k_\text{i}}$ obtained using super-Hubble modes for selected values of $x$, with $\frac{q_2}{k_\text{i}}=10^{12}$. We select $x=-0.5$ (black lines), $x=0$ (dark gray lines) and $x=0.5$ (light gray lines).}
\label{fig_K-SH-scales-supermassive}
\end{figure*}

In Fig.~\ref{fig_K-SH-scales-supermassive}, we show the super-massive analogue of Fig.~\ref{fig_K-SH-scales}. Although the corresponding plots are similar, the curves in the super-massive regime exhibit smooth oscillations in the UV region, reflecting the behavior of the mode functions.

\begin{figure}
\includegraphics[width=0.48\textwidth]{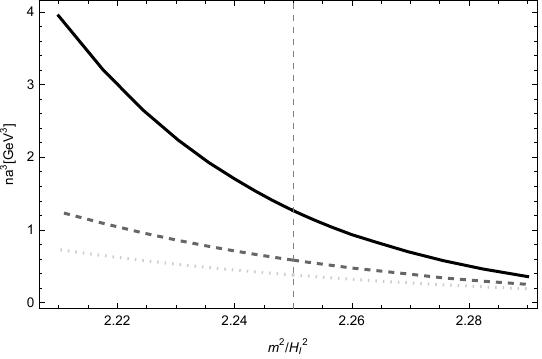}
\caption{Both axes are shown on linear scales. The y-axis is rescaled by a factor of $10^{-78}$. We show the scalar (black line), vector (dashed dark gray line) and tensor (dotted light gray line) contributions to the comoving number density of particles with respect to $\frac{m^2}{H_I^2}$. A dashed light gray line separates the massive (on the left) and super-massive (on the right) regions.}
\label{fig_nVSm}
\end{figure}

Finally, in Fig.~\ref{fig_nVSm} we summarize the dependence of the number density of produced particles on the graviton mass. We consider values of the graviton mass away from saturation of the Higuchi bound, and distinguish between massive and super-massive regimes. Specifically, we consider $\nu\in\left[0,\frac15\right]$ for the massive regime, and $\mu\in\left[0,\frac15\right]$ for the super-massive one.

\section{Final outlooks and perspectives}{\label{conclusions}}

In this work, we investigated scalar particle production induced by massive quantum spin-2 fields during inflation. Our purpose was to extend the semiclassical description of gravitational particle production, in which inhomogeneous classical scalar perturbations of the metric break translational invariance, allowing for the production of particle pairs with nonzero total momentum. To do so, we quantized the entire gravitational perturbation, obtaining a quantum tensor field, and then introduced a nonzero mass. We identified the excitations of this tensor field as massive spin-2 particles and investigated their conversion into scalar particle pairs at first order in the interaction between the two fields. In particular, the relevant interaction naturally emerged from the first order expansion of the scalar field Lagrangian around the background metric.

We described the quantum tensor field within the Pauli-Fierz theory, which consistently accounts for the propagating degrees of freedom of a massive spin-2 field. As a preliminary step, we considered the Pauli-Fierz theory in Minkowski spacetime. In this setting, the process is interpreted as the decay of a massive spin-2 particle into two scalar particles. We quantized both fields and derived the corresponding transition amplitude and the decay rate, recovering the kinematic condition that the graviton mass must exceed twice the mass of the scalar particles. We also identified the conditions under which the graviton lifetime is much shorter than the Hubble timescale, so that cosmic expansion can be neglected over the characteristic decay time. This analysis provided a benchmark for the subsequent generalization to curved spacetime.

Afterwards, we generalized the analysis to a conformally flat de Sitter spacetime, which we employed to model the inflationary phase. We accordingly formulated the Pauli-Fierz theory in curved spacetime, requiring that the constraints on the tensor field ensure the correct number of propagating degrees of freedom. This was possible because de Sitter spacetime belongs to the class of Einstein spacetimes, for which the transversality and tracelessness conditions can be recovered. By virtue of these conditions, we obtained equations of motion of the Klein-Gordon type for each component of the tensor field, with an effective squared mass differing from the squared graviton mass by twice the squared inflationary Hubble rate. Within an SVT decomposition, we solved the equations for all the scalar, transverse vector, and transverse-traceless tensor modes. We imposed Bunch-Davies initial conditions on all the free modes and determined the remaining modes by means of the transversality and tracelessness conditions. Further, we canonically normalized the scalar and vector modes to consistently determine their respective contributions to particle production.

We computed the production amplitude associated with the conversion of a massive graviton into two scalar particles, keeping the graviton mass as a free parameter. In particular, we only considered masses allowed by the Higuchi bound to prevent the emergence of ghost modes in the scalar sector. Moreover, we remained sufficiently far from the partially massless limit, at which the gauge structure of the theory changes. Within the mass range allowed by the Higuchi bound, we distinguished between two regimes, depending on whether the graviton mass was smaller or greater than three halves of the inflationary Hubble rate. We referred to these regimes as massive and super-massive, respectively. The first regime corresponds to a real order of the Hankel functions in the mode solutions, while in the second the corresponding order is purely imaginary.

Under these assumptions, we computed the production amplitude for the scalar, vector, and tensor sectors separately. In particular, we discussed the dependence of the amplitude on the initial and final particle momenta, as well as on the emission angle of the two scalar particles. In the massive regime, we found that the transition probability decreases with increasing graviton momentum, with the scalar, vector and tensor contributions exhibiting nearly identical momentum dependence. By contrast, in the super-massive regime, the imaginary order of the Hankel functions induces oscillations in the transition probability. In the calculations, we chose the UV cutoff to ensure that all the relevant modes remained deeply outside the Hubble radius. Accordingly, we restricted our analysis to the long-wavelength contribution to particle production during inflation, avoiding the UV-sensitive regions of the spectrum. The so-obtained comoving abundance exhibited a strong mass dependence within the investigated mass range, decreasing with increasing graviton mass. In particular, we found that the scalar sector provides the dominant contribution to the comoving particle abundance throughout the mass range under consideration.
These results highlight the relevance of the additional helicity states of massive gravitons in gravitational particle production during inflation.

As a possible extension of our work, one could investigate the production of other particle species from massive gravitons, including massive vector particles and fermions. Moreover, a further development would consist in investigating whether the massless, partially massless and massive formulations of linearized gravity can be related within a more general theoretical description, exploring the possibility of overcoming the restrictions imposed by the Higuchi bound. In this context, one could investigate the restoration of gauge symmetry in the massive Pauli-Fierz theory, by means of a mechanism analogous to the Stückelberg mechanism for vector fields. Other perspectives include the investigation of second order contributions in perturbation theory and the analysis of the entanglement generated between the produced particle pairs in momentum space.

\section*{Acknowledgments}
The authors acknowledge the discussions with Ginestra Bianconi and Marco Pettini about related topics. OL is thankful to the Istituto
Nazionale di Fisica Nucleare (INFN), Iniziativa Specifica
QGSKY. 

\bibliography{bibliography}

\clearpage
\onecolumngrid
\allowdisplaybreaks[2]
\appendix

\section{Calculation of the amplitude in flat spacetime}{\label{app_flat-calculation}}

In this section, we compute Eq. (\ref{eq_sum-over-helicities-flat}). Considering its left-hand side, we obtain
\begin{equation}
\frac{1}{2}\left[\frac{1}{5}\frac{4}{\overline{M}_\text{Pl}^2}q_1^\mu q_2^\nu q_1^\alpha q_2^\beta\left(\sum_{\lambda=-2}^2\epsilon_{\mu\nu}^{(\lambda)}({\bf p})\epsilon_{\alpha\beta}^{(\lambda)}{}^*({\bf p})\right)\right]=\frac{2}{5\overline{M}^2_\text{Pl}}q_1^\mu q_2^\nu q_1^\alpha q_2^\beta \mathcal{P}_{\mu\nu,\alpha\beta}(p),
\end{equation}
where we use Eq. (\ref{eq_complete-epsilon-flat}) for the sum over the helicities. In particular, we want to compute
\begin{equation}
q_1^{\mu}q_2^{\nu}q_1^{\alpha}q_2^{\beta}\mathcal{P}_{\mu\nu,\alpha\beta}=q_1^{\mu}q_2^{\nu}q_1^{\alpha}q_2^{\beta}\Bigg[\frac12\Pi_{\mu\alpha}\Pi_{\nu\beta}+\frac12\Pi_{\mu\beta}\Pi_{\nu\alpha}-\frac13
\Pi_{\mu\nu}\Pi_{\alpha\beta}\,\Bigg].
\end{equation}
We consider each of the three terms separately, obtaining
\begin{widetext}
\begin{subequations}
\begin{align}
&q_1^{\mu}q_2^{\nu}q_1^{\alpha}q_2^{\beta}\Pi_{\mu\alpha}\Pi_{\nu\beta}=q_1^{\mu}q_2^{\nu}q_1^{\alpha}q_2^{\beta}\left(\eta_{\mu\alpha}-\frac{p_{\mu}p_{\alpha}}{m^2}\right)\left(\eta_{\nu\beta}-\frac{p_{\nu}p_{\beta}}{m^2}\right)=q_1^2q_2^2-\frac{q_1^2(q_2\cdot p)^2+q_2^2(q_1\cdot p)^2}{m^2}+\frac{(q_1\cdot p)^2(q_2\cdot p)^2}{m^4},\\
&q_1^{\mu}q_2^{\nu}q_1^{\alpha}q_2^{\beta}\Pi_{\mu\beta}\Pi_{\nu\alpha}=q_1^{\mu}q_2^{\nu}q_1^{\alpha}q_2^{\beta}\left(\eta_{\mu\beta}-\frac{p_{\mu}p_{\beta}}{m^2}\right)\left(\eta_{\nu\alpha}-\frac{p_{\nu}p_{\alpha}}{m^2}\right)=(q_1\cdot q_2)^2-\frac{2(q_1\cdot q_2)(q_2\cdot p)(q_1\cdot p)}{m^2}+\frac{(q_1\cdot p)^2(q_2\cdot p)^2}{m^4},\\
&q_1^{\mu}q_2^{\nu}q_1^{\alpha}q_2^{\beta}\Pi_{\mu\nu}\Pi_{\alpha\beta}=q_1^{\mu}q_2^{\nu}q_1^{\alpha}q_2^{\beta}\left(\eta_{\mu\nu}-\frac{p_{\mu}p_{\nu}}{m^2}\right)\left(\eta_{\alpha\beta}-\frac{p_{\alpha}p_{\beta}}{m^2}\right)=(q_1\cdot q_2)^2-\frac{2(q_1\cdot q_2)(q_2\cdot p)(q_1\cdot p)}{m^2}+\frac{(q_1\cdot p)^2(q_2\cdot p)^2}{m^4},
\end{align}
\end{subequations}
\end{widetext}
respectively. Summing the three yields
\begin{widetext}
\begin{equation}
q_1^{\mu}q_2^{\nu}q_1^{\alpha}q_2^{\beta}P_{\mu\nu,\alpha\beta}(p)=\frac{1}{6}\left\{\left[3q_1^2q_2^2+(q_1\cdot q_2)^2\right]-\frac{3q_1^2(q_2\cdot p)^2+3q_2^2(q_1\cdot p)^2+2(q_1\cdot q_2)(q_2\cdot p)(q_1\cdot p)
}{m^2}+\frac{4(q_1\cdot p)^2(q_2\cdot p)^2}{m^4}\right\}.
\end{equation}
\end{widetext}
To proceed, we use the following relation,
\begin{equation}
p=q_1+q_2\implies m^2\equiv p^2=(q_1+q_2)^2=q_1^2+q_2^2+2(q_1\cdot q_2),
\end{equation}
following from four-momentum conservation and the on-shell condition $p^2=m^2$. Accordingly, considering on-shell particles, we obtain
\begin{widetext}
\begin{equation}
\begin{split}
&6q_1^{\mu}q_2^{\nu}q_1^{\alpha}q_2^{\beta}P_{\mu\nu,\alpha\beta}(p)=3q_1^2q_2^2+\left(\frac{m^2-q_1^2-q_2^2}{2}\right)^2-\frac{1}{m^2}\bigg{[}3q_1^2(q_2^2+q_1\cdot q_2)^2+3q_2^2(q_1^2+q_1\cdot q_2)^2+\\&+2(q_1\cdot q_2)(q_2^2+q_1\cdot q_2)(q_1^2+q_1\cdot q_2)\bigg{]}+\frac{4}{m^4}\left[(q_1^2+q_1\cdot q_2)(q_2^2+q_1\cdot q_2)\right]^2=\\&=3q_1^2q_2^2+\frac{m^4-2m^2(q_1^2+q_2^2)+(q_1^2+q_2^2)^2}{4}-\frac{1}{m^2}\bigg{[}3q_1^2\left(q_2^2+\frac{m^2-q_1^2-q_2^2}{2}\right)^2+3q_2^2\left(q_1^2+\frac{m^2-q_1^2-q_2^2}{2}\right)^2+\\&+(m^2-q_1^2-q_2^2)\left(q_2^2+\frac{m^2-q_1^2-q_2^2}{2}\right)\left(q_1^2+\frac{m^2-q_1^2-q_2^2}{2}\right)\bigg{]}+\frac{4}{m^4}\left(q_2^2+\frac{m^2-q_1^2-q_2^2}{2}\right)^2\left(q_1^2+\frac{m^2-q_1^2-q_2^2}{2}\right)^2=\\&=3q_1^2q_2^2+\frac{m^4-2m^2(q_1^2+q_2^2)+(q_1^2+q_2^2)^2}{4}-\frac{3}{4m^2}\left[q_1^2\left(m^2-q_1^2+q_2^2\right)^2+q_2^2\left(m^2+q_1^2-q_2^2\right)^2\right]+\\&+\frac{\left(m^2-q_1^2+q_2^2\right)\left(m^2+q_1^2-q_2^2\right)}{4m^2}\left[\frac{\left(m^2-q_1^2+q_2^2\right)\left(m^2+q_1^2-q_2^2\right)}{m^2}-\left(m^2-q_1^2-q_2^2\right)\right]=\\&=3q_1^2q_2^2+\frac{m^4-2m^2(q_1^2+q_2^2)+(q_1^2+q_2^2)^2}{4}-\frac{3}{4m^2}\left[m^4\left(q_1^2+q_2^2\right)-2m^2\left(q_1^2-q_2^2\right)^2+\left(q_1^2+q_2^2\right)\left(q_1^2-q_2^2\right)^2\right]+\\&+\frac{m^4-\left(q_1^2-q_2^2\right)^2}{4m^2}\left[\frac{m^4-\left(q_1^2-q_2^2\right)^2}{m^2}-m^2+\left(q_1^2+q_2^2\right)\right]=\\&=3q_1^2q_2^2+\frac{m^4}{4}-\frac{m^2\left(q_1^2+q_2^2\right)}{2}+\frac{\left(q_1^2+q_2^2\right)^2}{4}-\frac{3m^2\left(q_1^2+q_2^2\right)}{4}+\frac{3\left(q_1^2-q_2^2\right)^2}{2}-\frac{3\left(q_1^2+q_2^2\right)\left(q_1^2-q_2^2\right)^2}{4m^2}+\\&+\left[\frac{m^2}{4}-\frac{\left(q_1^2-q_2^2\right)^2}{4m^2}\right]\left[\left(q_1^2+q_2^2\right)-\frac{\left(q_1^2-q_2^2\right)^2}{m^2}\right]=\\&=\frac{m^4}{4}-m^2\left(q_1^2+q_2^2\right)+3q_1^2q_2^2+\frac{\left(q_1^2+q_2^2\right)^2}{4}+\frac{5\left(q_1^2-q_2^2\right)^2}{4}-\frac{\left(q_1^2+q_2^2\right)\left(q_1^2-q_2^2\right)^2}{m^2}+\frac{\left(q_1^2-q_2^2\right)^4}{4m^4}=\\&=\frac{m^4}{4}-m^2\left(q_1^2+q_2^2\right)+\frac{3\left(q_1^4+q_2^4\right)+2q_1^2q_2^2}{2}-\frac{\left(q_1^2+q_2^2\right)\left(q_1^2-q_2^2\right)^2}{m^2}+\frac{\left(q_1^2-q_2^2\right)^4}{4m^4}.
\end{split}
\end{equation}
\end{widetext}
The produced particle pairs consist of two identical particles, and therefore $q_1^2=q_2^2=m_{\phi}^2$, yielding
\begin{widetext}
\begin{equation}
q_1^{\mu}q_2^{\nu}q_1^{\alpha}q_2^{\beta}P_{\mu\nu,\alpha\beta}(p)=\frac{1}{6}\left(\frac{m^4}{4}-2m^2m^2_{\phi}+4m^4_{\phi}\right)=\frac{1}{24}\left(m^4-8m^2m^2_{\phi}+16m^4_{\phi}\right)^2=\frac{1}{24}\left(m^2-4m^2_{\phi}\right)^2.
\end{equation}
\end{widetext}

\section{Canonical quantization of scalar and vector modes}{\label{app_canonical_quantization}}

In this section, the canonical quantization of the scalar and vector modes is discussed in greater detail. Starting from the free Pauli-Fierz Lagrangian in conformally flat de Sitter, and substituting for $h_{\mu\nu}$ the respective SVT mode decomposition, in principle we obtain an action in Fourier space that contains all the modes, $A_{\bf k}$, $B_{\bf k}$, $\psi_{\bf k}$ and $E_{\bf k}$ for the scalar sector, $V_{\bf k}^{(\lambda)}$ and $F_{\bf k}^{(\lambda)}$ for the vector sector and $h_{\bf k}^{(\lambda)}$ for the tensor sector. In particular, the three sectors are independent of each other, and we can separate the overall action into three contributions, say $\mathcal{S}_\text{PF}^{(S)}$, $\mathcal{S}_\text{PF}^{(V)}$ and $\mathcal{S}_\text{PF}^{(T)}$, for the scalar, vector and tensor sectors, respectively. The tensor part of the action turns out to be
\begin{equation}
\begin{split}
&\mathcal{S}_\text{PF}^{(T)}=\int d\eta\int\frac{d^3k}{(2\pi)^3}\text{ }\sum_{\lambda=\pm 2}\frac{1}{2a^2}\times \\
&\quad \quad  \quad \times \Bigg\{\left|h_{\bf k}^{(\lambda)}{}'(\eta)\right|^2-\Omega^2_h(\eta,{\bf k})\left|h_{\bf k}^{(\lambda)}(\eta)\right|^2\Bigg\},
\end{split}
\label{eq_tensor_action_Fourier}
\end{equation}
with $\Omega^2_h(\eta,{\bf k})\equiv k^2+a^2m^2-2\mathcal{H}^2$. This describes the propagation of two physical transverse and traceless tensor modes $h_{\bf k}^{(\lambda)}$, for $\lambda=\pm 2$. No normalization constants are necessary in this case to obtain canonical modes. Indeed, it is straightforward to verify that
\begin{equation}
h_{\bf k}^{(\lambda)}h_{\bf k}^{(\lambda)}{}'^*-h_{\bf k}^{(\lambda)}{}^*h_{\bf k}^{(\lambda)}{}'=ia^2.
\label{eq_wronskian-hk}
\end{equation}
The vector and scalar actions are more involved. In particular, in the vector sector, only $F_{\bf k}^{(\lambda)}$ turns out to be a physical degree of freedom, while $V_{\bf k}^{(\lambda)}$ is determined by the constraint
\begin{equation}
V_{\bf k}^{(\lambda)}=\frac{k^2}{k^2+a^2m^2}\left[F_{\bf k}^{(\lambda)}{}'-2\mathcal{H}F_{\bf k}^{(\lambda)}\right].
\label{eq_constraint_Vk-Fk}
\end{equation}
By replacing $V_{\bf k}^{(\lambda)}$ in the action with its expression in terms of $F_{\bf k}^{(\lambda)}$ and $F_{\bf k}^{(\lambda)}{}'$,  we obtain the action in Eq. (\ref{eq_vector_action_Fourier}). There, the oscillation frequency is defined as
\begin{equation}
\Omega_F^2(\eta,{\bf k})\equiv k^2+a^2m^2-2\mathcal{H}^2\left(\frac{3k^2+a^2m^2}{k^2+a^2m^2}\right).
\label{eq_oscillation_frequency-vector}
\end{equation}
We have two propagating degrees of freedom, embedded in $F_{\bf k}^{(\lambda)}$, with $\lambda=\pm 1$. However, these modes are not canonically normalized, and we can find the proper normalization constants according to the procedure illustrated in Sec. \ref{subcanonical-normalization}.

The same analysis can be done for the scalar modes. In the scalar sector, only $E_{\bf k}$ has a kinetic term in the action, and thus propagates as an independent degree of freedom. In particular, firstly we remove $A_{\bf k}$ and $B_{\bf k}$ from the action, through the constraint equations
\begin{widetext}
\begin{subequations}
\begin{align}
&A_{\bf k}=\frac{1}{6\mathcal{H}^2}\left[-4\mathcal{H}k^2B_{\bf k}-6\mathcal{H}\psi_{\bf k}'+2\mathcal{H}k^2E_{\bf k}'+\left(12\mathcal{H}^2-2k^2-3a^2m^2\right)\psi_{\bf k}-k^2\left(4\mathcal{H}^2-a^2m^2\right)E_{\bf k}\right],
\label{eq_constraint-Ak}\\
&B_{\bf k}=\frac{2k^2}{4k^2+3a^2m^2}E_{\bf k}'-\frac{k^2\left(4\mathcal{H}^2-a^2m^2\right)}{\mathcal{H}(4k^2+3a^2m^2)}E_{\bf k}-\frac{2k^2+3a^2m^2}{\mathcal{H}(4k^2+3a^2m^2)}\psi_{\bf k},
\label{eq_constraint-Bk}
\end{align}
\end{subequations}
\end{widetext}
so that we are left with $\psi_{\bf k}$ and $E_{\bf k}$. Then, after some calculations, the kinetic term of $\psi_{\bf k}$ also cancels out, yielding a proper constraint equation for $\psi_{\bf k}$:
\begin{equation}
\psi_{\bf k}=\frac{4\mathcal{H}k^4E_{\bf k}'-k^2a^2m^2\left[2k^2+3a^2m^2-6\mathcal{H}^2\right]E_{\bf k}}{6\mathcal{H}^2(4k^2+3a^2m^2)-(2k^2+3a^2m^2)^2}.
\label{eq_constraint-Psik}
\end{equation}
Finally, we obtain the action in Eq. (\ref{eq_scalar_action_Fourier}) for $E_{\bf k}$. There, the oscillation frequency $\Omega_E^2(\eta,{\bf k})$ is defined as
\begin{widetext}
\begin{equation}
\Omega_E^2(\eta,{\bf k})\equiv k^2+a^2m^2-2\mathcal{H}^2\left(\frac{36\mathcal{H}^4(4k^2+a^2m^2)-6\mathcal{H}^2(2k^2+3a^2m^2)^2+6k^2a^4m^4+9a^6m^6}{12\mathcal{H}^4(4k^2+3a^2m^2)-2\mathcal{H}^2(2k^2+3a^2m^2)^2}\right).
\label{eq_oscillation_frequency-scalar}
\end{equation}
\end{widetext}
In this case, we have only one propagating degree of freedom, embedded in $E_{\bf k}$. Once again, this is not canonically normalized, and the normalization constants should be computed as shown in Sec. \ref{subcanonical-normalization}.

\section{The Higuchi bound}{\label{app_Higuchi}}

The relation between $m^2$ and $2H_I^2$ has been widely discussed in the scientific literature \cite{Higuchi:1986py, Deser:2001pe, deRham:2012kf, Fasiello:2012rw, Luben:2020wim}. From a theoretical standpoint, there exists a theoretical limit in physics, known as the Higuchi bound, determining the minimum mass required for a massive spin-2 particle to remain physically stable in a de Sitter universe. In particular, the bound requires $m^2\ge 2H_I^2$. If the mass drops below this threshold, the longitudinal modes of the field carry negative kinetic energy, leading to the emergence of ghost-like modes. The possibility of having $m^2=2H_I^2$ is known as partially massless gravity, and it refers to a situation where the massive spin-2 field gains an additional gauge symmetry, making the scalar mode associated with the 0-helicity state a purely gauge degree of freedom. This mode completely decouples from the theory, so that only 4 physical degrees of freedom propagate, corresponding to helicities $\lambda=\pm 1, \pm 2$.

From an experimental perspective, conversely, the mass of the graviton seems to have an upper bound of roughly $m\sim 10^{-22}\text{ eV}$ \cite{LIGOScientific:2021sio}, and thus $m^2\ll 2H_I^2$.

In order to avoid the emergence of ghost-like particles, carrying intrinsic instability problems, in this work we respect the Higuchi bound, considering $m^2>2H_I^2$. However, we should reconcile our model with experimental data. One possible explanation is to assume that
\begin{itemize}
\item[-] the graviton during the inflationary stage has an effective squared mass, $m^2_{\text{eff}}=m^2+\delta m^2$, while
\item[-] only the bare mass remains relevant at late times.
\end{itemize}
As an explanation, we may assume $\delta m^2\propto \phi^2$, with $\phi$ the inflaton field. Indeed, during the inflationary stage, we can approximate $\phi\simeq \phi_0=\text{const.}$, whereas when inflation ends $\phi\to 0$. In particular, assuming that the inflaton field value is comparable to the inflationary energy scale, $\phi_0\sim H_I$, we may guess $m^2_{\text{eff}}=m^2+(2+\xi)H_I^2$, with $\xi\ge 0$. In this way, $\xi<<1$ recovers the massive regime, while $\xi\ge 1$ recovers the super-massive regime. Thus, we would have
\begin{equation}
m^2_{\text{eff}}\simeq \begin{cases}
(2+\xi)H_I^2\ge 2H_I^2 & (\text{during inflation})\\ m^2\ll H_I^2 & (\text{when inflation ends})
\end{cases}.
\label{eq_effective-mass-squared}
\end{equation}
In this regard, the Higuchi bound would be satisfied in the de Sitter universe characterizing the inflationary epoch, while experimental measurements should detect much smaller masses at the present epoch, consistently with current observations.

\section{Helicity sum of the squared amplitude}{\label{app_amplitude-massive-calculation}}

In this section, we compute the amplitude in Eq. (\ref{eq_amplitude-massive}). We have
\begin{widetext}
\begin{equation}
\begin{split}
&\sum_{\lambda}\left|\braket{\hat{\phi}({\bf q_1})\hat{\phi}({\bf q_2})|\hat{S}|\hat{h}({\bf p},\lambda)}\right|^2=\frac{1}{M^2_{\text{Pl}}}\sum_{\lambda}\left|\mathcal{A}_{00}+2\mathcal{A}_{0i}+\mathcal{A}_{ij}\right|^2=\frac{1}{M^2_{\text{Pl}}}\sum_{\lambda}\Bigg{|}\delta_{0\lambda}\frac{\delta^{(3)}(\mathbf{p}-\mathbf{q}_1-\mathbf{q}_2)}{(2\pi)^{3/2}}
\mathcal I_{00}+\\&-2\left[\delta_{\lambda 0}\frac{\delta^{(3)}({\bf{p}}-{\bf{q_1}}-{\bf{q_2}})}{(2\pi)^{3/2}}\mathcal{I}_{0i}^{(S)}-i\left(\delta_{\lambda 1}+\delta_{\lambda,-1}\right)\frac{\delta^{(3)}({\bf{p}}-{\bf{q_1}}-{\bf{q_2}})}{(2\pi)^{3/2}}\left({\bf{\epsilon}^{(\lambda)}}({\bf p})\cdot{\bf{q_2}}\right)\mathcal{I}_{0i}^{(V)}\right]+\\&+\Bigg{[}\delta_{0\lambda}
\frac{\delta^{(3)}(\mathbf{p}-\mathbf{q}_1-\mathbf{q}_2)}
{(2\pi)^{3/2}}\mathcal{I}_{ij}^{(S)}-i\left(\delta_{1\lambda}+\delta_{-1\lambda}\right)
\frac{2\delta^{(3)}(\mathbf{p}-\mathbf{q}_1-\mathbf{q}_2)}
{(2\pi)^{3/2}}
\left({\bf \epsilon^{(\lambda)}(\mathbf{p})}\cdot {\bf q_2}\right)\left(q_1^2-q_2^2\right)\mathcal{I}_{ij}^{(V)}+\\&-\left(\delta_{2\lambda}+\delta_{-2\lambda}\right)\frac{2\delta^{(3)}(\mathbf{p}-\mathbf{q}_1-\mathbf{q}_2)}
{(2\pi)^{3/2}}
(q_1)_i(q_2)_j\epsilon^{(\lambda)}_{ij}(\mathbf{p})\mathcal{I}_{ij}^{(T)}\Bigg{]}\Bigg{|}^2=\\&=\frac{\delta^{(3)}\left({\bf p}-{\bf q_1}-{\bf q_2}\right)}{M^2_{\text{Pl}}}\frac{V}{(2\pi)^6}\sum_{\lambda}\Bigg{|}\delta_{0\lambda}\left[\mathcal{I}_{00}-2\mathcal{I}_{0i}^{(S)}+\mathcal{I}_{ij}^{(S)}\right]-2i\left(\delta_{1\lambda}+\delta_{-1\lambda}\right)\left({\bf \epsilon^{(\lambda)}(p)}\cdot{\bf q_2}\right)\left[\left(q_1^2-q_2^2\right)\mathcal{I}_{ij}^{(V)}-\mathcal{I}_{0i}^{(V)}\right]+\\&-2\left(\delta_{2\lambda}+\delta_{-2\lambda}\right)(q_1)_i(q_2)_j\epsilon^{(\lambda)}_{ij}(\mathbf{p})\mathcal{I}_{ij}^{(T)}\Bigg{|}^2=\\&=\frac{\delta^{(3)}\left({\bf p}-{\bf q_1}-{\bf q_2}\right)}{M^2_{\text{Pl}}}\frac{V}{(2\pi)^6}\sum_{\lambda}\Bigg{[}\delta_{0\lambda}\left|\mathcal{I}_{00}-2\mathcal{I}_{0i}^{(S)}+\mathcal{I}_{ij}^{(S)}\right|^2+4\left(\delta_{1\lambda}+\delta_{-1\lambda}\right)\left|{\bf \epsilon^{(\lambda)}(p)}\cdot{\bf q_2}\right|^2\left|\left(q_1^2-q_2^2\right)\mathcal{I}_{ij}^{(V)}-\mathcal{I}_{0i}^{(V)}\right|^2+\\&+4\left(\delta_{2\lambda}+\delta_{-2\lambda}\right)\left|(q_1)_i(q_2)_j\epsilon^{(\lambda)}_{ij}(\mathbf{p})\right|^2\left|\mathcal{I}_{ij}^{(T)}\right|^2\Bigg{]}=\\&=\frac{\delta^{(3)}\left({\bf p}-{\bf q_1}-{\bf q_2}\right)}{M^2_{\text{Pl}}}\frac{V}{(2\pi)^6}\Bigg{[}\left|\mathcal{I}_{00}-2\mathcal{I}_{0i}^{(S)}+\mathcal{I}_{ij}^{(S)}\right|^2+4\sum_{\lambda=\pm 1}\left|{\bf \epsilon^{(\lambda)}(p)}\cdot{\bf q_2}\right|^2\left|\left(q_1^2-q_2^2\right)\mathcal{I}_{ij}^{(V)}-\mathcal{I}_{0i}^{(V)}\right|^2+\\&+4\sum_{\lambda=\pm 2}\left|(q_1)_i(q_2)_j\epsilon^{(\lambda)}_{ij}(\mathbf{p})\right|^2\left|\mathcal{I}_{ij}^{(T)}\right|^2\Bigg{]}=\\&=\frac{\delta^{(3)}\left({\bf p}-{\bf q_1}-{\bf q_2}\right)}{M^2_{\text{Pl}}}\frac{V}{(2\pi)^6}\Bigg{[}\left|\mathcal{I}_{00}-2\mathcal{I}_{0i}^{(S)}+\mathcal{I}_{ij}^{(S)}\right|^2+4(q_2)_i(q_2)_j\left\{\sum_{\lambda=\pm 1}\epsilon_i^{(\lambda)}({\bf p})\epsilon_j^{(\lambda)*}({\bf p})\right\}\left|\left(q_1^2-q_2^2\right)\mathcal{I}_{ij}^{(V)}-\mathcal{I}_{0i}^{(V)}\right|^2+\\&+4(q_1)_i(q_2)_j(q_1)_l(q_2)_m\left\{\sum_{\lambda=\pm 2}\epsilon^{(\lambda)}_{ij}(\mathbf{p})\epsilon^{(\lambda)*}_{lm}(\mathbf{p})\right\}\left|\mathcal{I}_{ij}^{(T)}\right|^2\Bigg{]}.
\label{eq_amplitude-summed-massive-calculation}
\end{split}
\end{equation}
\end{widetext}
Finally, by using Eqs. (\ref{eq_propr-compl-pol-vect})-(\ref{eq_propr-compl-pol-tens}) and the relation for the contractions of the projectors with the momenta,
\begin{equation}
P_{ij,lm}({\bf p})(q_1)_i(q_1)_l(q_2)_j(q_2)_m=\frac{q_1^4q_2^4(1-x^2)^2}{2p^4},
\end{equation}
we straightforwardly obtain Eq. (\ref{eq_amplitude-summed-massive}).

\end{document}